\documentclass[pdflatex,sn-mathphys-num]{sn-jnl}

\usepackage{graphicx}
\usepackage{bm}
\usepackage[title]{appendix}
\usepackage{xcolor}
\usepackage{booktabs}
\let\orcidlogo\relax
\usepackage{orcidlink}
\usepackage{amsmath,amssymb,bm,booktabs,graphicx,xcolor,hyperref}
\hypersetup{colorlinks=true,linkcolor=blue!60!black,citecolor=blue!60!black,urlcolor=blue!60!black}
\allowdisplaybreaks

\newcommand{\fpi}{f_\pi}
\newcommand{\veff}{V_{\mathrm{eff}}}
\newcommand{\vCM}{V_{\mathrm{CM}}}
\newcommand{\HCM}{H_{\mathrm{CM}}}
\newcommand{\muCM}{\mu_{\mathrm{CM}}}
\newcommand{\xmin}{x_{h,\min}}
\newcommand{\Ndyn}{N_{\rm dyn}}
\newcommand{\Ncan}{N_{\rm can}}
\newcommand{\Nmic}{N_{\rm mic}}
\newcommand{\NE}{N_{\rm E}}
\newcommand{\Tt}{\mathcal T}

\begin{document}

\title{{Thermodynamic and dynamical instability of the Canfora--Maeda black hole}}

\author*[1]{\fnm{Jos\'e F.} \sur{Rodr\'iguez-Ruiz} \orcidlink{0000-0003-3627-5084}}\email{jrodriguez154@uan.edu.co}

\affil*[1]{\orgdiv{Departamento de F\'isica}, \orgname{Universidad Antonio Nari\~no}, \orgaddress{\city{Bogot\'a Distrito Capital}, \postcode{110231}, \country{Colombia}}}

\author*[2]{\fnm{L. M.} \sur{Becerra} \orcidlink{0000-0002-3262-5545}}\email{laura.becerra@umayor.cl}

\affil*[2]{\orgdiv{Centro Multidisciplinario de F\'isica, Vicerrector\'ia de Investigaci\'on}, \orgname{Universidad Mayor}, \orgaddress{\city{Santiago de Chile}, \postcode{8580745}, \country{Chile}}}
\abstract{
Canfora and Maeda found an exact Einstein--Skyrme black hole, for massless pions,
whose hedgehog profile is frozen on the equator of the target three-sphere. Its
small black holes have positive heat capacity, which has been read as a sign of local thermodynamic stability. 
We show that, in unbounded space, these black holes are
neither thermodynamically nor dynamically stable, for every coupling and horizon
size. Linear radial pion perturbations decouple from the metric and see a potential
that is negative everywhere outside the horizon, so a tilt of the profile off the
equator grows in time. The same tilt lowers the mass at fixed horizon area, without
bound as the tilted region grows. The instability does not rely on the asymptotic region: a reflecting
wall at $2.305$ horizon radii, which holds the profile on the equator, already traps a
growing mode, and no smaller constant serves the whole family. The heat capacity
misses the instability because it measures the curvature of the Euclidean action only along the
family of solutions. In a cavity, the Hessian of the reduced action splits into a
family part, fixed by the cavity heat capacity $C_R$, and the radial pulsation
operator.  Hence, in the spherical hedgehog sector the number of static canonical negative
modes equals the number of growing modes, plus one when $C_R<0$. A positive $C_R$ is
thus necessary but not sufficient for canonical stability, and its sign does not
decide dynamical stability. As the cavity grows, $C_R$ tends to the heat capacity
$C=dE/dT$ used in the literature, while the growing modes multiply without bound. A
positive $C$ therefore does not certify stability.}
\maketitle
\section{Introduction}
The heat capacity $C=dE/dT$ is the quickest stability test a black hole can be given, and a positive value is commonly read as
local stability. The converse is known to fail, since an isolated Schwarzschild black hole has negative heat capacity yet is
dynamically stable (see, e.g., Ref.~\cite{Wald:1995yp}). Its thermodynamic instability is the Gross--Perry--Yaffe negative mode of the Euclidean action, which
has no growing counterpart for the four-dimensional hole itself but reappears as the threshold mode of the
Gregory--Laflamme instability of the black string \cite{Hawking1976,GPY1982,Reall2001}. For vacuum, charged and rotating
black holes in a cavity or in anti-de Sitter space, canonical negative modes have been matched to thermodynamic
instabilities \cite{York1986,BBWY1990,Prestidge2000,GregoryRoss2001,MonteiroSantos2009,MPS2009}, and for black branes the relation between
thermodynamic and dynamical instability was clarified by Gubser--Mitra, Reall and Hollands--Wald
\cite{GubserMitra2000,Reall2001,HollandsWald2013}. The common tool is Poincar\'e's method of linear series. Along a
one-parameter family of equilibria, the number of unstable modes of an isolated system (fixed energy) can change only at a bifurcation or at a turning point of the energy, where the heat capacity $C = dE/dT$ passes through zero, and not at a turning point of the temperature, where it changes sign through a divergence
\cite{Katz1978,Sorkin1981,Sorkin1982}; for a system in a heat bath (fixed temperature) the two roles are exchanged. It has been applied to black holes \cite{KOK1993,ArcioniLozano2005} and, as
catastrophe theory, to hairy black holes by Maeda, Tachizawa, Torii and Maki \cite{MTTM1994,TMT1995}.

The method of linear series locates where stability can change along a family; it does not tell how many unstable
directions transverse to the family a given equilibrium already has. For hairy black holes that number is exactly what the
heat capacity cannot see. We make the count explicit for spherically symmetric hairy black holes and apply it to an exact
solution where the heat-capacity argument has been used from the start. Asymptotically flat black holes with Skyrme hair were
discovered by Luckock and Moss \cite{Luckock1986} and, in the full coupled Einstein--Skyrme system, by Droz, Heusler and
Straumann \cite{Droz1991} and Bizo\'n and Chmaj \cite{Bizon1992}; they come in two branches, the lower-mass branch being
linearly stable against radial perturbations \cite{HDS1992,Bizon1992}. Canfora and Maeda \cite{Canfora2013} later found a
distinct, closed-form black hole of the same theory with a constant hedgehog profile frozen on the equator of the target
$S^3$. Its metric combines the solid-angle deficit of a global monopole \cite{Barriola1989,Gibbons1991} with an
inverse-square term fixed by the Skyrme coupling that mimics a Reissner--Nordstr\"om charge. Its small black holes
have positive heat capacity, which Canfora and Maeda interpreted as local thermodynamic stability \cite{Canfora2013}. The
geometry has since been used as a fixed background for lensing, shadows, test-field quasinormal modes, extended and
anti-de Sitter thermodynamics, and $SU(N)$ generalizations
\cite{CES2018,AhmedShadow2026,Sudhanshu2026,AhmedQNM2026,Khasanov2026,FloresAlfonso2019,Khan2020,Senjaya2026,HenriquezBaez2026}.
Test fields are unaffected by our findings, but the viability of the background depends on the dynamics of the Skyrme
field that supports it, whose perturbations have not been analyzed before.

We show that every Canfora--Maeda black hole is dynamically unstable. The mechanism is geometric. The equator of $S^3$ is a
maximum of the angular gradient energy, and the field slips off it like a rubber band off the equator of a ball. In the
mathematical literature this is the instability of the equator map \cite{JaegerKaul1983}; here it takes place outside a
horizon, and neither gravity, nor the Skyrme term, nor the
horizon cures it. We prove that the existence of a growing mode is decided within $z_{\mathcal B} \approx 2.3047725$
horizon radii for every coupling and horizon size, and that this constant cannot be lowered. The growth rate of the
fastest mode is fixed by the potential within about ten horizon radii, and the inverse-square tail adds an infinite sequence of
slower modes.

We solve the Hamiltonian constraint and show that the
regularized mass at fixed horizon area decreases without bound when the profile is moved off the equator. We use the reduced Euclidean
action in a cavity with all boundary and conical terms, a form suited to a spacetime that is not asymptotically flat, and we
show that its Hessian splits into two independent parts. The first describes a change of the horizon radius along the
black-hole family and is controlled by the cavity heat capacity. The second describes a change of the Skyrme profile at fixed
horizon radius, and an explicit identity equates it with the radial pulsation operator for every static
hedgehog black hole. We use one stability criterion throughout. No small change may increase the total entropy, that of the
black hole alone at fixed energy, or that of the black hole and its heat bath at fixed temperature. We call the independent
perturbations that violate it negative modes. Two counting rules follow. At fixed energy the number of negative modes equals
the number of radially growing modes; at fixed temperature the number of static ones exceeds it by one whenever the heat
capacity is negative. For Canfora--Maeda the second part is exact in the full Euclidean action as well. The microcanonical rule is the spherical, hedgehog-sector form of the Hollands--Wald correspondence \cite{HollandsWald2013}.

All results refer to the spherically symmetric hedgehog sector, which is closed under the Einstein--Skyrme equations.
Of the three pion directions in $S^3$ it keeps one, the profile $F$ normal to the equatorial $S^2$; the two directions
$\delta\hat{\bm n}$ tangent to it admit no spherically symmetric mode (a tangent field invariant under combined rotations and
isorotations vanishes) and are frozen together with all $\ell\ge1$ perturbations. Finding a growing mode in this sector
suffices to prove instability; the absence of one (as in a sufficiently small cavity) establishes only radial stability. Canonical counts refer to static negative modes of the reduced Euclidean action; non-static (Matsubara) modes are treated in Appendix~\ref{app:modes}.

\section{Model, conventions and the Canfora--Maeda solution}\label{sec:model}
\subsection{Action, stress-energy tensor and spherical reduction}
We work in four spacetime dimensions with metric signature $(-,+,+,+)$ and units $c=\hbar=1$. The Einstein--Skyrme action
is
\begin{equation}
  I_{\rm L} = \int d^4x\,\sqrt{-g}\left(\frac{R}{16\pi G} + \mathcal L\right),\quad
  \mathcal L = \frac{\fpi^2}{16}\operatorname{Tr}(L_\mu L^\mu)
  + \frac{1}{32e^2}\operatorname{Tr}\!\big([L_\mu,L_\nu][L^\mu,L^\nu]\big),
  \label{eq:action}
\end{equation}
where $R$ is the Ricci scalar, $G$ is Newton's constant, $\fpi$ is the pion decay constant, $e$ is the dimensionless
Skyrme coupling, and $L_\mu \equiv U^\dagger\partial_\mu U$ is the left-invariant Maurer--Cartan current of the
$SU(2)$-valued Skyrme field $U(x)$. Writing $L_\mu = L^a_\mu T_a$ with anti-Hermitian generators $T_a = -\tfrac{i}{2}\tau_a$
($\tau_a$ the Pauli matrices, $\operatorname{Tr}(T_a T_b) = -\tfrac{1}{2}\delta_{ab}$), the first term in $\mathcal L$ is
the nonlinear sigma model and the second is the quartic Skyrme term. Varying the matter action $I_{\rm m} = \int d^4x\,\sqrt{-g}\,\mathcal L$ with respect to
$g^{\mu\nu}$ gives the Skyrme stress-energy tensor,
\begin{equation}
  \begin{aligned}
  T_{\mu\nu} \equiv -\frac{2}{\sqrt{-g}}\frac{\delta I_{\rm m}}{\delta g^{\mu\nu}}
  &= -\frac{\fpi^2}{8}\operatorname{Tr}\!\left(L_\mu L_\nu - \tfrac{1}{2}g_{\mu\nu}L_\alpha L^\alpha\right) \\
  &\quad -\frac{1}{8e^2}\operatorname{Tr}\!\left(g^{\alpha\beta}[L_\mu,L_\alpha][L_\nu,L_\beta]
    -\tfrac{1}{4}g_{\mu\nu}[L_\alpha,L_\beta][L^\alpha,L^\beta]\right),
  \end{aligned}
  \label{eq:Tmunu}
\end{equation}
which sources Einstein's equations $G_{\mu\nu} = 8\pi G\,T_{\mu\nu}$. Canfora and Maeda \cite{Canfora2013} use
$K = \fpi^2/4$ and $\lambda = 4/(e^2\fpi^2)$, while Bizo\'n and Chmaj \cite{Bizon1992} use $f_{\rm BC} = \fpi/2$ and
$e_{\rm BC} = e$. Ref.~\cite{Canfora2013} denotes the profile function by $\alpha$, whereas here $\alpha$ is the
dimensionless gravitational coupling defined below.

For a time-dependent spherically symmetric spacetime we write the metric in areal-radius coordinates as
\begin{equation}
  ds^2 = -A(t,r)^2 N(t,r)\,dt^2 + \frac{dr^2}{N(t,r)} + r^2\,(d\theta^2 + \sin^2\theta\,d\phi^2),\
  N(t,r) \equiv 1 - \frac{2Gm(t,r)}{r},
  \label{eq:metric}
\end{equation}
where $m(t,r)$ is the Misner--Sharp mass function and $A(t,r)$ is the lapse factor\footnote{The lapse is $A(t,r)\sqrt{N(t,r)}$.}. The spherically symmetric hedgehog
ansatz for the Skyrme field is
\begin{equation}
  U(t,r,\theta,\phi) = \cos F(t,r)\,\mathbf{1} + i\sin F(t,r)\,\hat{\bm n}\cdot\bm\tau,\quad
  \hat{\bm n} = (\sin\theta\cos\phi,\;\sin\theta\sin\phi,\;\cos\theta),
  \label{eq:hedgehog}
\end{equation}
where the profile function $F(t,r)$ is the polar angle (colatitude) on the target $S^3$. Here $F=0$ and $F=\pi$ are the poles,
and $F=\pi/2$ is the equator. Following Ref.~\cite{Bizon1992}, we measure lengths in units of the Skyrme length
$\sqrt\lambda = 2(e \fpi)^{-1}$ and define
\begin{equation}
  \tau = \frac{t}{\sqrt\lambda},\qquad x = \frac{r}{\sqrt\lambda},\qquad  \mu = \frac{Gm}{\sqrt\lambda},\qquad
  \alpha  = \pi G\fpi^2,
  \label{eq:dict}
\end{equation}
so that $N = 1 - 2\mu/x$. Direct evaluation of \eqref{eq:action}--\eqref{eq:hedgehog} gives the exact reduced matter Lagrangian density
\begin{equation}
  4\pi G r^2 A\,\mathcal L = \frac{\alpha}{2}A\left(\frac{u}{A^2 N}\,F_\tau^2 - u N F_x^2 - v\right),
  \label{eq:Lred}
\end{equation}
where
\begin{equation}
  u(x,F) \equiv x^2 + 2\sin^2 F,\qquad v(x,F) \equiv \sin^2 F\left(2 + \frac{\sin^2 F}{x^2}\right).
  \label{eq:uv}
\end{equation}
The function $u$ is the stiffness against radial gradients and $\tfrac{1}{2}v$ is the angular
gradient energy density, which is maximal on the equator $F=\pi/2$.
Throughout, a subscript $x$, $\tau$, $\rho$ or $z$ on a function denotes a partial derivative, and a subscript $F$ on $u$ or $v$ a
partial derivative at fixed $x$.

The $tt$, $tr$ and $rr-tt$ Einstein equations are, respectively,
\begin{align}
  \mu_x &= \frac{\alpha}{2}\left(\frac{u}{A^2 N}\,F_\tau^2 + u N F_x^2 + v\right),\nonumber\\
  \mu_\tau &= \alpha N u F_\tau F_x,\nonumber \\
  \frac{A_x}{A} &= \frac{\alpha}{x}\,u\left(F_x^2 + \frac{F_\tau^2}{A^2 N^2}\right).
  \label{eq:td_einstein}
\end{align}
Varying the action \eqref{eq:Lred} with respect to $F$ gives the Skyrme equation
\begin{equation}
  -\partial_\tau\!\left(\frac{u}{AN}\,F_\tau\right) + \partial_x\!\big(u A N F_x\big)
  + \frac{A}{2}\left(\frac{u_F}{A^2 N}\,F_\tau^2 - u_F N F_x^2 - v_F\right) = 0,
  \label{eq:td_skyrme}
\end{equation}
with $u_F = 2\sin 2F$ and $v_F = 2\sin 2F\,(1+\sin^2 F/x^2)$. In the static case they reduce to \cite{Bizon1992}
\begin{align}
  \mu_x &= \frac{\alpha}{2}\big(u N F_x^2 + v\big),\nonumber\\
  \frac{A_x}{A} &= \frac{\alpha}{x}\,u F_x^2, \nonumber\\
  \big(u A N F_x\big)_x &= A\sin 2F\left(1 + N F_x^2 + \frac{\sin^2 F}{x^2}\right).
  \label{eq:bg}
\end{align}
The first equation in \eqref{eq:bg} is the Hamiltonian constraint, which does not involve $A$.

We measure the Hawking temperature $T$, Bekenstein--Hawking entropy $S$ and mass $M$ of a black hole with outer horizon
at $x = x_h$ ($N(x_h)=0$, $\mu(x_h) = x_h/2$) in the units
\begin{equation}
  \Tt \equiv 4\pi\sqrt\lambda\,T = A(x_h)N_x(x_h),\qquad
  \kappa_H \equiv \frac{\Tt}{2},\qquad
  S = \frac{\pi\lambda}{G}\,x_h^2,\qquad
  M = \frac{\sqrt\lambda}{G}\,\mu,
  \label{eq:thermo_units}
\end{equation}
where $\kappa_H$ is the dimensionless surface gravity and $A\to 1$ at infinity. The first law $dM = T\,dS$ then reads
$d\mu = \tfrac{1}{2}\Tt\,x_h\,dx_h$.

\subsection{The Canfora--Maeda black hole and its thermodynamics}
\begin{figure}[t]
  \centering
  \includegraphics[width=0.90\textwidth]{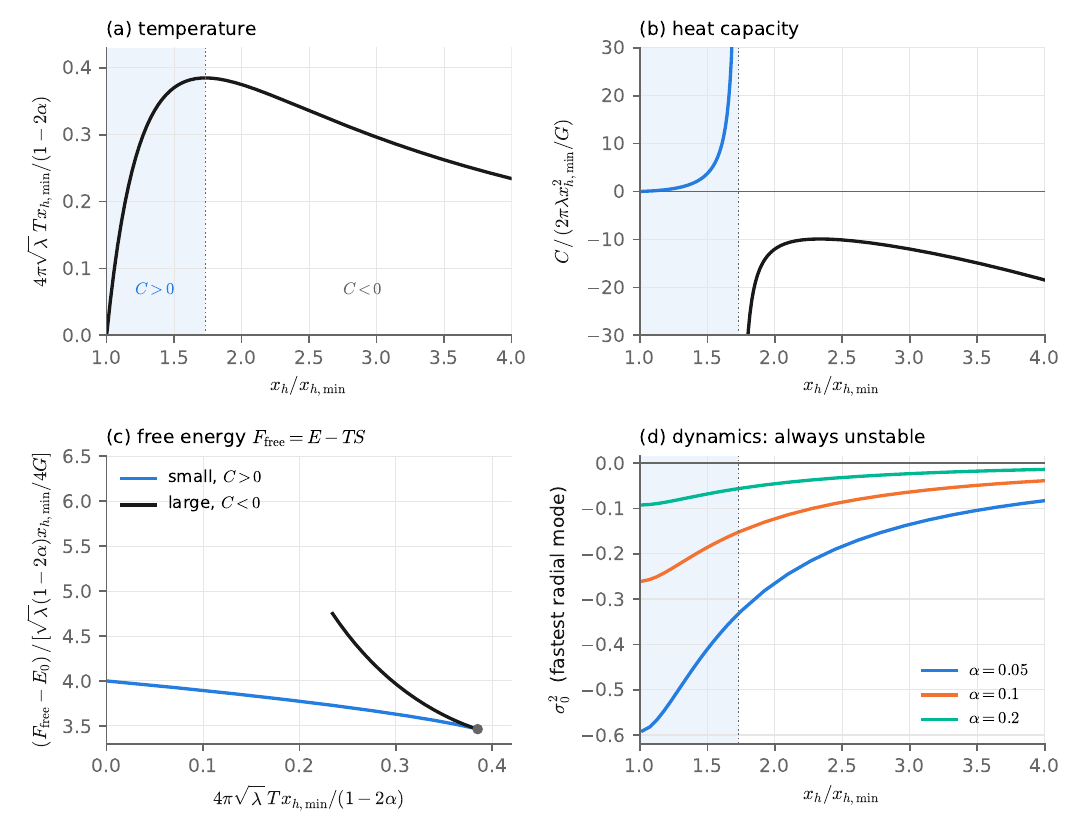}
  \caption{Thermodynamics versus radial dynamics of Canfora--Maeda black holes. (a) Temperature, (b) heat capacity and
  (c) free energy $F_{\rm free} = E - TS$ (with $E_0$ subtracted), Eqs.~\eqref{eq:CMthermo}--\eqref{eq:CMC}, are
  universal functions of $x_h/\xmin$; $C > 0$ in the shaded window $x_h < \sqrt{3}\,\xmin$. (d) Squared growth rate
  $\sigma_0^2$ of the fundamental (fastest-growing) radial mode for $\alpha = 0.05, 0.1, 0.2$, negative for every black
  hole and smooth across $x_h = \sqrt{3}\,\xmin$ (dotted), where $C$ changes sign.}
  \label{fig:thermo}
\end{figure}

Setting $F_0 = \pi/2$ (or $\pi/2 + k\pi$, $k\in\mathbb Z$) gives $F_{0,x} = 0$ and $\sin 2F_0 = 0$. The profile equation in
\eqref{eq:bg} holds identically, and the normalization at infinity gives $A_0 = 1$. The remaining equation, $\mu_x = \alpha[1 + 1/(2x^2)]$,  can be integrated, yielding  the exact Canfora--Maeda
metric \cite{Canfora2013}
\begin{equation}
  N(x) = 1 - 2\alpha - \frac{2\muCM}{x} + \frac{\alpha}{x^2} = (1-2\alpha)\frac{(x-x_+)(x-x_-)}{x^2},
  \label{eq:N}
\end{equation}
with $0 < \alpha < \tfrac{1}{2}$ so that $N(\infty) = 1-2\alpha > 0$. A non-extremal black hole has its outer horizon at
$x_h \equiv x_+ > \xmin \equiv \sqrt{\alpha/(1-2\alpha)}$, and its  inner horizon at $x_- = \alpha/[(1-2\alpha)x_h] $.
Its mass
parameter $\muCM$ and temperature $\Tt$ are
\begin{align}
  \muCM(x_h) &= \frac{1}{2}\left[(1-2\alpha)x_h + \frac{\alpha}{x_h}\right],\nonumber\\
  \Tt(x_h) &= \frac{1-2\alpha}{x_h} - \frac{\alpha}{x_h^3} = \frac{1-2\alpha}{\xmin}\,\frac{y^2-1}{y^3},\quad
  y \equiv \frac{x_h}{\xmin} > 1.
  \label{eq:CMthermo}
\end{align}
Because $\mu(x) = \alpha x + \muCM - \alpha/(2x)$ grows linearly at large $x$, the spacetime is asymptotically conical and carries a solid-angle
deficit $8\pi\alpha$ like a global monopole \cite{Barriola1989}. Its total energy diverges
linearly and there is no ADM mass. Integrating the first law $\delta E = T\,\delta S$ defines $E = (\sqrt\lambda/G)\muCM
+ E_0$ up to an undetermined constant $E_0$ \cite{Canfora2013}. The heat capacity, $C$, and Helmholtz free energy, $F_{\rm free}$, take the
universal form
\begin{align}
  C = \frac{dE}{dT} &= \frac{2\pi\lambda\,\xmin^2}{G}\,\frac{y^2(y^2-1)}{3-y^2},\nonumber\\
  F_{\rm free} = E - TS &= \frac{\sqrt\lambda\,(1-2\alpha)\,\xmin}{4G}\left(y + \frac{3}{y}\right) + E_0.
  \label{eq:CMC}
\end{align}
The temperature peaks at $y = \sqrt{3}$. The heat capacity $C$ is therefore positive ($C>0$) for $\xmin < x_h < \sqrt{3}\,\xmin$, which corresponds to the lower branch of
$F_{\rm free}$,  and negative ($C<0$) for $x_h > \sqrt{3}\,\xmin$ (Fig.~\ref{fig:thermo}a--c). This is the same behavior as that of the
Reissner--Nordstr\"om black hole at fixed charge. This is the basis of the local thermodynamic stability claim of Ref.~\cite{Canfora2013}.
With $A=1$, $\partial_t$ has norm $\sqrt{1-2\alpha}$ at infinity; rescaling $t$ to unit norm rescales $T$, $E$, and all
growth rates by the same positive factor $(1-2\alpha)^{-1/2}$ and leaves the sign of $C$ and of $\sigma^2$ unchanged.

The window $C>0$ is a window of very small black holes. Since $\alpha\lambda = 4\pi G/e^2$, the minimum radius is
$r_{\min} = \sqrt\lambda\,\xmin = \sqrt{4\pi G/(1-2\alpha)}\,/e$. Up to a numerical factor, this is the Planck length divided by $e$,
and for small $\alpha$ it does not depend on $\fpi$. The entropy in the window varies from $4\pi^2/[e^2(1-2\alpha)]$ to three times this value. For $e\simeq5$, as in
nuclear physics, and $\alpha\ll1$ this gives  $1.6<S<4.7$, which is too small for black-hole thermodynamics to be
trusted. The thermodynamic statements below (Sec.~\ref{sec:why}), and the stability claim they address, therefore assume a weak coupling,
$e^2\ll4\pi^2$, for which $S\gg1$. The dynamical instability (Sec.~\ref{sec:instab}) needs no such assumption, because it is a classical instability of the field equations and holds for
Canfora--Maeda black holes of every size, including large holes ($x_h\gg\xmin$) that are safely semiclassical even at $e\simeq5$.

\section{Linear radial perturbations and instability}\label{sec:instab}

\subsection{The Canfora--Maeda potential and its spectrum}\label{sec:CMspec}

The perturbation equations for the general static hedgehog black hole are derived in Appendix~\ref{app:linear}. We now apply them to the Canfora--Maeda background, for which $F_0=\pi/2$, $A_0=1$, and $N_0=N$ is given by equation~\eqref{eq:N}. Since $F_{0,x} = 0$, both equations in \eqref{eq:constraints} give
$\delta\mu = 0$ and $\delta(A_x/A) = 0$, so that, at linear order, the Skyrme field decouples from the metric perturbation. The physical reason is that  the matter Lagrangian density \eqref{eq:Lred} and all components of the stress-energy tensor \eqref{eq:Tmunu} depend on $F$
only through $\partial_\mu F\,\partial_\nu F$ and $\sin^2 F$.  Both have zero first variation at $F_0=\pi/2$, $F_{0,x}=0$. Hence
$\delta T_{\mu\nu} = 0$ at $O(\delta F)$ and the pion perturbation propagates on the fixed background metric. Moreover, since $F_0$ is
constant, $\delta F$ is also invariant under infinitesimal diffeomorphisms in the $(t,r)$ plane.

The instability can be traced to the angular gradient energy density. Since $\sin^2(\tfrac{\pi}{2}+\delta F) = 1 - \delta F^2 + O(\delta F^4)$, the angular energy expands as
\begin{equation}
  \frac{1}{2}v\!\left(x,\frac{\pi}{2}+\delta F\right)
  = \left(1 + \frac{1}{2x^2}\right) - \left(1 + \frac{1}{x^2}\right)\delta F^2 + O(\delta F^4).
  \label{eq:vexp}
\end{equation}
The quadratic term is negative: perturbing $F$ towards either pole lowers the angular energy
at every radius  (near the vacuum $F_0=0$ the same term is positive and produces the $\ell=1$ barrier $+2/x^2$).

Since
$u_F = 0$ on the equator and the kinetic terms are quadratic, \eqref{eq:td_skyrme} linearizes to
\begin{equation}
  \partial_x\big(N u\,\partial_x\delta F\big) - \frac{u}{N}\,\partial_\tau^2\delta F
  + 2\left(1 + \frac{1}{x^2}\right)\delta F = 0,\qquad u = x^2+2.
  \label{eq:CMwave}
\end{equation}
We now set $\delta F=e^{i\sigma\tau}\xi /\sqrt{u}$, multiply by $N$, and introduce the tortoise coordinate through $\partial_\rho=N\partial_x$. This gives
\begin{equation} \label{eq:HCM}
  \HCM\,\xi = \sigma^2\xi,\qquad \HCM \equiv -\frac{d^2}{d\rho^2} + \vCM(\rho),
\end{equation}
with
$
  \vCM = (\sqrt u)_{\rho\rho}/\sqrt u - (2N/u)\left(1+1/x^2\right).
$
Using $(\sqrt u)_{\rho\rho}/\sqrt u = (N/u)(xN_x + 2N/u)$ and
$xN_x = 2\muCM/x - 2\alpha/x^2$, we obtain
\begin{equation}
  \vCM(x) = \frac{N}{x^2+2}\left[-\frac{2(x^2+1)}{x^2} + \frac{2\muCM}{x} - \frac{2\alpha}{x^2}
  + \frac{2N}{x^2+2}\right].
  \label{eq:VCM}
\end{equation}
This agrees with the general potential in \eqref{eq:schrod}--\eqref{eq:U12} evaluated at $F_0=\pi/2$ and
$A_0=1$. We call $\HCM$ the pulsation operator of Canfora--Maeda\footnote{We keep the symbols $H$ and $\veff$ for a general background and use $\HCM$ and $\vCM$ for the
Canfora--Maeda black hole. The operator $\HCM$ acts on the same class of functions as $H$.}.

Three elementary properties of the potential in \eqref{eq:VCM} fix the qualitative
structure of the spectrum.
\begin{enumerate}
\item The potential is strictly negative outside the horizon: for $x > x_h$, $0 < N < 1-2\alpha$, so $2N/(x^2+2) < 2/x^2$. Since
  $x_h > \xmin$ implies $\alpha/x_h^2 < 1-2\alpha$, also $2\muCM/x < 2\muCM/x_h = (1-2\alpha) + \alpha/x_h^2 < 2 - 4\alpha$.
  The bracket in \eqref{eq:VCM} is therefore smaller than $-4\alpha - 2\alpha/x^2 < 0$, and $\vCM(x) < 0$ for all $x > x_h$.
  \item It vanishes at the horizon: as $\rho\to-\infty$, one has $\vCM \propto N \propto e^{2\kappa_H\rho}$ (the short-distance
  fall to the center of a $-c/r^2$ potential is cut off by the horizon).
\item At large distance it has a supercritical attractive tail: as $x\to\infty$, $\rho \simeq x/(1-2\alpha)$ and
  \begin{equation}
    \vCM \simeq -\frac{2(1-2\alpha)}{x^2} \simeq -\frac{c}{\rho^2},\qquad c = \frac{2}{1-2\alpha} > 2.
    \label{eq:tail}
  \end{equation}
\end{enumerate}

\begin{figure}[t]
  \centering
  \includegraphics[width=\textwidth]{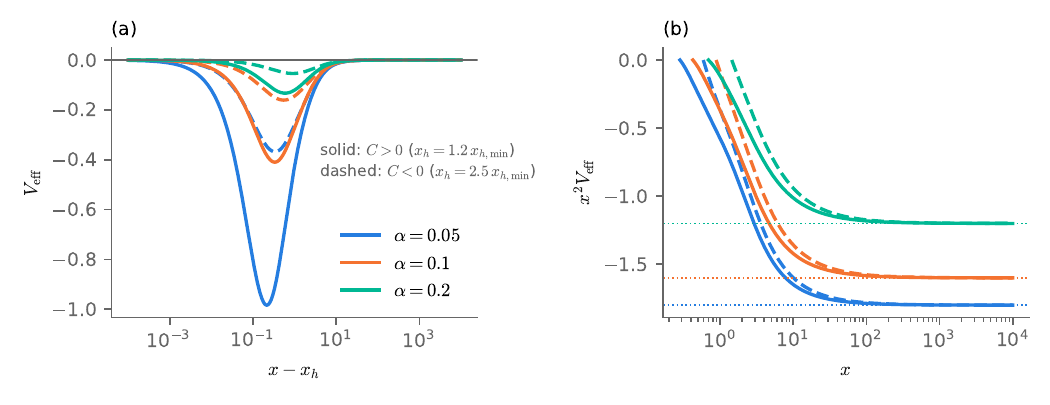}
  \caption{(a) Effective potential \eqref{eq:VCM} of Canfora--Maeda black holes for $\alpha=0.05,0.1,0.2$, with
  $x_h=1.2\,\xmin$ (solid, $C>0$) and $x_h=2.5\,\xmin$ (dashed, $C<0$). It is negative for every $x>x_h$.
  (b) $x^2\veff$ approaches $-2(1-2\alpha)$ (dotted), the attractive inverse-square tail \eqref{eq:tail}.}
  \label{fig:pot}
\end{figure}

In the coordinate $\rho$ both the horizon and infinity are infinitely far away, and $\vCM$ is bounded and
vanishes at both ends  (see Fig.~\ref{fig:pot} for the potential at three couplings, in both thermodynamic regimes). The problem is that of a quantum particle on the whole line in an attractive well. Thus $\sigma^2$ is
real,  every eigenvalue of $\HCM$ satisfies $\sigma_n^2 \ge \min\vCM > -\infty$, the bound states have
$\sigma^2<0$, and the continuum starts at $\sigma^2=0$ \cite{ReedSimon2,ReedSimon}. No boundary condition  beyond normalizability is needed at the horizon or at infinity. Radial signals travel at unit speed in
$\rho$. A perturbation that starts near the hole therefore never reaches infinity in a finite time, and it leaves both
$F(\infty)=\pi/2$ and the deficit angle untouched.

Each negative eigenvalue $\sigma_n^2 = -|\sigma_n|^2$ is an exponentially growing mode $\delta F \propto e^{|\sigma_n|\tau}$.
Near the horizon, the normalizable eigenfunction behaves as $\xi \propto e^{|\sigma_n|\rho}$. In terms of the advanced
time $\tau_+ = \tau + \rho$, one has $\delta F \propto e^{|\sigma_n|\tau_+}[1 + O(x-x_h)]$, which is smooth on the future
horizon. At infinity, the eigenfunction decays as $e^{-|\sigma_n|\rho}$, so it has finite kinetic and potential energy (by energy conservation, their sum vanishes for a purely growing mode). The eigenvalues are ordered
$\min\vCM \le \sigma_0^2 < \sigma_1^2 < \dots < 0$, so the nodeless $n=0$ mode grows fastest. For any static hedgehog black hole we denote by $\Ndyn$ the
number of negative eigenvalues of its operator $H$ (here $\HCM$) in the spherical hedgehog sector, that is, the number of exponentially growing modes;
with a reflecting wall at $x = X$ (Sec.~\ref{sec:local}) we write $\Ndyn(X)$.

\subsection{Analytic bound on the first node}\label{sec:local}
To separate the near-hole physics from the conical asymptotics, we place a reflecting wall at $x = X$ (areal radius
$R = \sqrt\lambda\,X$) and impose $\xi(X) = 0$ there.\footnote{The condition $\xi(X)=0$ holds the field on the equator at the wall, which is the choice most favorable to
stability. If the field were free at the wall, a uniform perturbation would cost no radial gradient energy and would lower the
angular energy at every radius, so a cavity of any size would be unstable.} Extending a trial function by zero beyond $X$ preserves its Rayleigh quotient, so
the lowest eigenvalue with the wall, $\sigma_0^2(X)$, does not increase as $X$ grows and bounds the infinite-line eigenvalue from
above,
\begin{equation}
  \sigma_0^2 \le \sigma_0^2(X)\qquad\text{for every } X > x_h.
  \label{eq:monotone}
\end{equation}
An instability therefore exists if $\sigma_0^2(X)<0$ for some $X$. Consider the static ($\sigma=0$) perturbation, $\xi_{\rm st}$, that is bounded at the horizon, and let $x_1$ be its first node. As for a one-dimensional quantum well, $\sigma_0^2(X)<0$ as soon as $X>x_1$.  
For our benchmark black hole ($\alpha=0.05$, $x_h=1.2\,\xmin$, $C>0$),  $x_1=1.5410\,x_h$, $\sigma_0^2(2x_h) = -0.0429$, $\sigma_0^2(3x_h) = -0.2107$, $\sigma_0^2(10x_h) = -0.5275$, and
$\sigma_0^2(100x_h) = \sigma_0^2(\infty) = -0.538112$. Thus, a small cavity is enough to decide \emph{whether} an instability exists, but not \emph{how fast} it grows. The growth rate of the fundamental mode is fixed by the potential out to about $10\,x_h$ (setting $\vCM=0$ beyond that radius changes $\sigma_0^2$ by only $0.1\%$).

As A.~Zengino\u{g}lu pointed out to us (private communication), once the wall passes the node, the growth rate $\gamma$ (with time dependence $e^{\gamma\tau}$, so $\gamma=|\sigma_0(X)|>0$ for a growing mode and $\gamma<0$ for a purely damped one) at first rises linearly with $X-x_1$. The derivation is simplest in a time coordinate that is regular on the future horizon \cite{Zenginoglu2011}, here the advanced time $\tau_+$. Setting $\xi=e^{\gamma\rho}\chi$, so that $\delta F=e^{\gamma\tau_+}\chi/\sqrt u$, turns \eqref{eq:HCM} with $\sigma^2=-\gamma^2$ into $\chi_{\rho\rho}+2\gamma\,\chi_\rho-\vCM\,\chi=0$, where $\chi$ is regular at the horizon and $\gamma$ enters linearly. We multiply this equation by $\xi_{\rm st}$, normalized to $\xi_{\rm st}=1$ at the horizon, and integrate from the horizon to the wall. To leading order the term proportional to $\gamma$ reduces to the horizon value $\xi_{\rm st}^2=1$, which gives
\begin{equation*}
  \gamma \simeq \left(\frac{d\xi_{\rm st}}{d\rho}\right)^{\!2}_{x=x_1}\big[\rho(X)-\rho(x_1)\big].
\end{equation*}
For the benchmark black hole $\gamma\simeq0.5596\,(X-x_1)/x_h$, which is about $5\%$ above the numerical value at $X-x_1=0.1\,x_h$. We computed the numerical value with the ingoing time $\tau_+$ and again with the static time $\tau$, and the two agree to $10^{-10}$. In a finite interval $\gamma$ would instead grow as a square root. Here the static perturbation tends to a constant at the horizon and is not normalizable, which makes the onset linear. For $X$ slightly below $x_1$ the same expression gives $\gamma<0$, so the instability sets in when a purely damped mode of the cavity passes through $\sigma=0$ and starts to grow.

Fig.~\ref{fig:thermo}d shows the fundamental eigenvalue $\sigma_0^2$ for $\alpha=0.05$, $0.1$ and $0.2$, while Table~\ref{tab:CM} lists $\min\vCM$ and the first three
unstable modes for six representative black holes (see Appendix~\ref{app:numerics} for the numerical methods
used to compute the modes). At fixed $\alpha$, the small $C>0$ black holes have the largest growth
rates.
In physical units the
fundamental $e$-folding time is $\sqrt\lambda/|\sigma_0|$ in coordinate time $t$, and
$\sqrt{1-2\alpha}\,\sqrt\lambda/|\sigma_0|$ for a distant static observer. For the benchmark, it is about $5\,r_h$.

We also use horizon-penetrating hyperboloidal coordinates \cite{Zenginoglu2011}. Their time slices run from the future horizon to future null infinity, and the growing radial modes are regular at both ends. At large distance such slices follow the retarded time $\tau_-=\tau-\rho$, and there $\sqrt u\,\delta F\propto e^{|\sigma_n|\tau_-}[1+O(1/x)]$. The radial profile of $\sqrt u\,\delta F$ is therefore finite and nonzero at both ends. The conical asymptotics do not spoil this property, because $N$ approaches the constant $1-2\alpha$ in powers of $1/x$. On these slices regularity replaces the boundary conditions and no outer cut-off is needed. The new time differs from $\tau$ only by a function of radius, so every growth rate is the same number as on the slices of constant $\tau$. We use both kinds of slices, as a check of one against the other. The eigenvalues printed in Table~\ref{tab:CM} were computed on slices of constant $\tau$, and collocation and shooting on the hyperboloidal slices reproduce all of them.

\begin{table}[t]
\centering
\caption{Minimum of the effective potential \eqref{eq:VCM} and the first three radial
unstable modes of Canfora--Maeda black holes (units of $e f_{\rm BC} = e\fpi/2$ and coordinate time $t$ of \eqref{eq:metric}). Rows with $y=1.2$ have
$C > 0$; rows with $y=2.5$ have $C < 0$. All digits are converged between Pr\"ufer shooting and Richardson-extrapolated
finite differences, both on slices of constant $\tau$. Collocation and shooting on hyperboloidal slices give the same digits. See Appendix \ref{app:numerics}.}
\label{tab:CM}
\vspace{4pt}
\footnotesize
\setlength{\tabcolsep}{4pt}
\begin{tabular}{cccccccc}
\toprule
$\alpha$ & $y=x_h/\xmin$ & $x_h$ & $C$ & $\min\vCM$ & $\sigma_0^2$ & $|\sigma_0|$ & $\sigma_1^2,\ \sigma_2^2$ \\
\midrule
$0.05$ & $1.2$ & $0.2828$ & $>0$ & $-0.98380$ & $-0.538112$ & $0.73356$ & $-6.52\times10^{-2},\ -2.45\times10^{-3}$ \\
$0.05$ & $2.5$ & $0.5893$ & $<0$ & $-0.36819$ & $-0.183577$ & $0.42846$ & $-1.47\times10^{-2},\ -2.97\times10^{-4}$ \\
$0.10$ & $1.2$ & $0.4243$ & $>0$ & $-0.41006$ & $-0.239204$ & $0.48909$ & $-4.01\times10^{-2},\ -2.33\times10^{-3}$ \\
$0.10$ & $2.5$ & $0.8839$ & $<0$ & $-0.16105$ & $-0.086310$ & $0.29378$ & $-9.17\times10^{-3},\ -2.80\times10^{-4}$ \\
$0.20$ & $1.2$ & $0.6928$ & $>0$ & $-0.13315$ & $-0.085932$ & $0.29314$ & $-2.24\times10^{-2},\ -2.93\times10^{-3}$ \\
$0.20$ & $2.5$ & $1.4434$ & $<0$ & $-0.05415$ & $-0.032021$ & $0.17894$ & $-5.62\times10^{-3},\ -3.91\times10^{-4}$ \\
\bottomrule
\end{tabular}
\end{table}

We now prove that $x_1$ always lies close to the horizon. From \eqref{eq:CMwave}, the quadratic static energy on
$(x_h,X)$ and the Rayleigh quotient are
\begin{equation}
  E_2[\varphi] = \int_{x_h}^{X} dx\,\left[N u\,\varphi_x^2 - 2\left(1 + \frac{1}{x^2}\right)\varphi^2\right],
  \
  \sigma_0^2(X) = \inf_{\varphi(X)=0}\frac{E_2[\varphi]}{\int_{x_h}^{X} dx\,(u/N)\,\varphi^2}.
  \label{eq:E2}
\end{equation}
An instability exists inside the wall if we find a trial function with finite norm and $E_2<0$. Rather than doing this for each black hole, we replace $N$ by the Schwarzschild metric function with the same horizon. 
For every $\alpha > 0$ and $x>x_h$,
$N = (1-2\alpha)(1-x_h/x)(1-x_-/x) < 1 - x_h/x$. Since $N$ multiplies only the positive gradient term,
 replacing $N$ by $1-x_h/x$ strictly increases $E_2$ for any non-constant $\varphi$.  A trial function with $E_2 \le 0$ in the comparison
geometry therefore has $E_2 < 0$ on every Canfora--Maeda black hole with that horizon, whatever $\alpha$ and $x_-$.  The deficit angle and the inverse-square
term  can only favor the instability. After
the replacement, with $z = x/x_h$,
\begin{equation}
  \begin{aligned}
  E_2\big|_{N\to 1-1/z} &= x_h\,\mathcal A[\varphi] + \frac{2}{x_h}\,\mathcal B[\varphi],\\
  \mathcal A[\varphi] &\equiv \int_1^{X/x_h} dz\,\big[(z^2-z)\varphi_z^2 - 2\varphi^2\big],\
  \mathcal B[\varphi] \equiv \int_1^{X/x_h} dz\,\left[\left(1-\frac{1}{z}\right)\varphi_z^2 - \frac{\varphi^2}{z^2}\right],
  \end{aligned}
  \label{eq:AB}
\end{equation}
where $\mathcal A$ comes from the quadratic (sigma-model) term of the Lagrangian and $\mathcal B$ from the quartic Skyrme
term. Neither contains a parameter, so $x_h$ enters only through the two coefficients. A single trial function with
$\mathcal A \le 0$ and $\mathcal B \le 0$ settles every $x_h$ at once. Stationarity of $\mathcal A$ and $\mathcal B$ gives the zero-energy equations
$z(z-1)\varphi_{zz}+(2z-1)\varphi_z+2\varphi=0$ and $z(z-1)\varphi_{zz}+\varphi_z+\varphi=0$, respectively. In the variable
$w=1-z$ both are hypergeometric equations with $c=1$, and their solutions regular at the horizon $z=1$ are
\begin{align}
  \psi_{\mathcal A}(z) &= {}_2F_1\!\left(\tfrac{1+i\sqrt7}{2},\tfrac{1-i\sqrt7}{2};1;1-z\right)
  = P_{-\frac12+\frac{i\sqrt7}{2}}(2z-1),\nonumber\\
  \psi_{\mathcal B}(z) &= {}_2F_1\!\left(\tfrac{-1+i\sqrt3}{2},\tfrac{-1-i\sqrt3}{2};1;1-z\right),
\end{align}
where ${}_2F_1(a,b;c;w)$
 is the Gauss hypergeometric function, and $P_\nu(t)$
is the Legendre
function of the first kind. Both solutions are real, because the upper parameters are complex conjugates, and equal $1$ at
the horizon; the second solution of each equation is logarithmic there. Their
first zeros are $z_{\mathcal A} = 2.1400513$ and $z_{\mathcal B} = 2.3047725$.

We now take $X = z_{\mathcal B} x_h$ and
$\psi \equiv \psi_{\mathcal B}$ on $1 < z < z_{\mathcal B}$. First, $\mathcal B[\psi] = 0$, because $\psi$ solves the corresponding Euler--Lagrange equation  and the boundary terms vanish (at $z=1$ because $1-1/z=0$ and at $z_{\mathcal B}$ because $\psi(z_{\mathcal B})=0$). Second, the same equation gives $[(z^2-z)\psi_z]_z = 2(z-1)\psi_z - \psi$, so one integration by parts yields
  \begin{equation}
    \mathcal A[\psi] = -\int_1^{z_{\mathcal B}} dz\,\big[(z-1)(\psi^2)_z + \psi^2\big]
    = -\big[(z-1)\psi^2\big]_1^{z_{\mathcal B}} = 0.
  \end{equation}

Hence $E_2[\psi] < 0$ strictly for every $\alpha > 0$ and every $x_h$. The trial function does not vanish at the horizon,
where the norm $\int d\rho\,u\,\varphi^2$ diverges. To make the norm finite we multiply $\psi$ by a cut-off that rises
linearly in $\rho$ from $0$ to $1$ over $(-2L,-L)$. Since
\begin{equation*}
  \int_{x_h}^{X} dx\,N u\,\varphi_x^2 = \int_{-\infty}^{\rho(X)} d\rho\,u\,\varphi_\rho^2,
\end{equation*}
this changes $E_2$ by only $O(1/L)$. Therefore $\sigma_0^2(z_{\mathcal B} x_h) < 0$, which proves
\begin{equation}
  x_1 < z_{\mathcal B}\,x_h = 2.3047725\,x_h \qquad\text{for all } 0 < \alpha < \tfrac{1}{2},\ x_h > \xmin.
  \label{eq:x1bound}
\end{equation}

The constant $z_{\mathcal B}$ is sharp and cannot be lowered, because some black holes come arbitrarily close to it. They
are the small holes far from extremality, $x_h\to0$ with $y\to\infty$ (which requires $\alpha\to0$). In this limit the
inner horizon drops out and $N\to1-1/z$, so the comparison geometry becomes exact.  Moreover, the Skyrme term dominates,
so only $\mathcal B$ matters in \eqref{eq:AB}. The first node then sits at the first zero of $\psi_{\mathcal B}$, and
$x_1/x_h\to z_{\mathcal B}$ (Appendix~\ref{app:sharp}). For large holes, $x_h\to\infty$ with $\alpha\to0$, the sigma-model
term dominates instead and $x_1/x_h\to z_{\mathcal A}$. Closer to extremality the node moves inwards. In the limit $\alpha\to0$ at fixed
$y$, $x_1/x_h$ tends to $1.073$, $1.638$, $2.297$ and $2.30477$ for $y = 1.01$, $1.2$, $10$ and $1000$, and $x_1 \to x_h$
near extremality ($x_1/x_h = 1.0008$ for $y=1.0001$).
Thus the \emph{existence} of the instability depends on neither the inverse-square tail nor any definition
of total mass.

\subsection{Infinite sequence and geometric mechanism}
The number of unstable modes is governed by the tail \eqref{eq:tail} of the potential. A one-dimensional potential that behaves as $-c/\rho^2$ with
$c > 1/4$ binds infinitely many negative-energy states, whose eigenvalues  accumulate at $\sigma^2 \to 0^-$ \cite{LL,ReedSimon}. Here $c = 2/(1-2\alpha) > 2$. The zero-energy solution oscillates at large distance as
$\xi \sim \sqrt\rho\cos(s\ln\rho + \varphi_0)$ with $s = \sqrt{2/(1-2\alpha) - \tfrac{1}{4}}$, so the nodes become
geometrically spaced ($\Delta\ln x \to \pi/s$) and the highly excited, shallow eigenvalues obey
$\sigma_{n+1}^2/\sigma_n^2 \to e^{-2\pi/s}$ as $n\to\infty$. The low-lying ratios are still far from this limit (for
the benchmark, $\alpha=0.05$, $y=1.2$, they are $0.12$ and $0.04$ against $e^{-2\pi/s} = 0.011$).

Physically, nothing in this instability requires gravity. As $\alpha\to 0$ the tail is $-2/\rho^2$ and
the instability persists. The mechanism is that of a rubber band stretched around the equator of a ball. The
band is in equilibrium, but the equator is the longest parallel, so any displacement towards a pole lets it shorten. Here
the hedgehog wraps every sphere of radius $r$ once around the equator of $S^3$, which is a two-sphere of unit radius. A perturbation
$F = \pi/2 + \varphi(r)$ shrinks the image to radius $\cos\varphi$ and releases angular gradient energy, while the variation
of $\varphi$ with $r$ costs radial gradient energy. In flat space and without the Skyrme term, the balance is
\begin{equation}
  \Delta E[\varphi] = \frac{K}{2}\int d^3x\,\left[(\partial_r\varphi)^2 - \frac{2}{r^2}\,\varphi^2\right],
  \label{eq:rubber}
\end{equation}
which has the form of the energy of a quantum particle in an attractive $-g/r^2$ potential with $g=2$. Localizing the particle near
the center costs kinetic energy, by the uncertainty principle, and this cost prevents collapse only for $g \le 1/4$,
the critical coupling, also known as the Hardy constant \cite{Lundholm2018,MorozSchmidt2010}. The hedgehog exceeds it by a
factor of eight, so the tilt always wins. The Skyrme term is also largest on the equator and reinforces the effect. In
the mathematical literature this is the instability of the equator map \cite{JaegerKaul1983}.

The Barriola--Vilenkin global monopole shares the $\lambda=0$ metric but behaves differently. Its field takes values on the
two-sphere itself, so there is no pole to slide towards, and in the sigma-model limit the hedgehog has the lowest possible
gradient energy \cite{BCL1986} (for the Higgs-triplet monopole with a radial modulus, angular stability was a
separate question \cite{Goldhaber1989,AchucarroUrrestilla2000}). In the Skyrme model the target $S^3$ offers one
more direction, and no topological charge prevents the wrapped two-sphere from slipping off the equator and shrinking to a
pole, because $\pi_2(S^3)=0$.

\section{Heat capacity and stability}\label{sec:why}
In Section~\ref{sec:instab} we established the instability dynamically. Here we ask why the standard thermodynamic test fails.
Small Canfora--Maeda black holes have $C>0$, which is usually read as local stability, yet every one of them has growing
modes. The answer is that the heat capacity measures the response only \emph{along} the one-parameter family of
equilibria, where the profile stays at $F=\pi/2$ and only $x_h$ changes, whereas the growing modes change the profile $F(x)$ at
fixed horizon area and so leave the family. We show this in two steps. Section~\ref{sec:energy} computes the mass
of a black hole at fixed horizon area as a function of the profile and finds that its second variation is exactly the
pulsation operator $\HCM$ of \eqref{eq:HCM}, so every growing mode is a direction that lowers the mass at fixed area.
Section~\ref{sec:hessian} states the stability criterion of each ensemble, shows that the Hessian of the Euclidean action splits into two independent parts, one for a change of the horizon radius along the
family, governed by the heat capacity, and one for a change of the profile at fixed horizon radius, governed by $\HCM$, and derives the
resulting counting rules.

\subsection{Mass at fixed horizon area and exact energy principle}\label{sec:energy}
Consider time-symmetric initial data ($F_\tau = 0$) with a minimal surface at $x_h$ and an
arbitrary profile $F(x)$. The only equation such data must satisfy is the Hamiltonian constraint in \eqref{eq:bg} with
$\mu(x_h) = x_h/2$. Because it is linear in $\mu$, it integrates in closed form to
\begin{equation}
  \mu(x) = e^{-\Phi(x)}\left[\frac{x_h}{2} + \frac{\alpha}{2}\int_{x_h}^{x} dx'\,e^{\Phi(x')}\big(u F_x^2 + v\big)\right],
  \qquad \Phi(x) = \alpha\int_{x_h}^{x} dx'\,\frac{u F_x^2}{x'}.
  \label{eq:constraint}
\end{equation}
For profiles approaching $\pi/2$ with finite energy,
\begin{equation*}
  \int_{x_h}^{\infty} dx\,\big(x^2 F_x^2 + \cos^2 F\big) < \infty,
\end{equation*}
the linear divergence $\mu \simeq \alpha x$ cancels and $\mu(x) - \alpha x$ has a finite limit, defining the regularized mass
$M[x_h;F] = (\sqrt\lambda/G)\lim_{x\to\infty}[\mu(x)-\alpha x]$ up to the same constant $E_0$. Changing the profile to
$F = \pi/2 + \varepsilon\varphi(x)$ at fixed $x_h$ and expanding \eqref{eq:constraint} with \eqref{eq:vexp} gives
\begin{equation}
  \Delta\mu_A \equiv \mu[x_h;\tfrac{\pi}{2}+\varepsilon\varphi] - \muCM(x_h)
  = \frac{\alpha}{2}\,\varepsilon^2 E_2[\varphi] + O(\varepsilon^4),
  \label{eq:DeltaM}
\end{equation}
where the backreaction $\Phi$ enters at $O(\varepsilon^2)$ and supplies the factor $N$ in \eqref{eq:E2}. At large $x$,
\begin{equation*}
  E_2[\varphi] \to \int dx\,\big[(1-2\alpha)x^2\varphi_x^2 - 2\varphi^2\big],
\end{equation*}
which is homogeneous of degree one under $x\to Lx$. Stretching a
negative-energy deformation by a factor $L$ multiplies $\Delta\mu_A$ by $L$. The mass at fixed horizon area is therefore
\emph{unbounded below}. As an explicit family, take the continuously differentiable shell
\begin{equation}
  \varphi_{p,q}(x) = h\big(\log_2(2x/p)\big)\big[1 - h\big(\log_4(x/q)\big)\big],\qquad
  h(\zeta) = \zeta^2(3-2\zeta)\ \text{on }[0,1]
  \label{eq:shell}
\end{equation}
($h=0$ for $\zeta<0$, $h=1$ for $\zeta>1$). For the benchmark black hole, $\varphi_{1,9}$ gives $E_2 = -15.447$ and exact
constraint ratios $\Delta\mu_A/(\tfrac{\alpha}{2}\varepsilon^2 E_2) = 0.8986\to 0.9999$ as $\varepsilon = 0.4\to 0.0125$.
For rescaled shells $\varphi_{L,9L}$ at $\varepsilon = 0.3$, $\Delta\mu_A/L \to -0.0296$ (at $L=64$, $\Delta\mu_A = -1.89$,
nearly nine times $\muCM = 0.216$).

Equation \eqref{eq:DeltaM} is for the Canfora--Maeda solution. An energy principle of the same form holds for \emph{every} static hedgehog black hole, even when the metric responds at
first order (see Appendix~\ref{app:energy} for the proof).
This answers the question of this section at the level of energies. The right-hand side of \eqref{eq:energy_principle}
is the energy of the perturbation computed with the pulsation operator. Therefore $\Ndyn$, the number of negative eigenvalues
of $H$, i.e.\ of exponentially growing radial modes (Sec.~\ref{sec:CMspec}), is also the number of independent changes of the
profile that lower the mass at fixed horizon area. A growing mode is thus a direction in which the black hole
can lower its mass without changing its horizon area; equivalently, as shown in Sec.~\ref{sec:hessian}, a direction in
which it gains entropy at fixed energy. The heat capacity cannot see these directions, because it only compares
neighboring members of the family. For Canfora--Maeda there are infinitely many of them, whatever the sign of $C$.

\subsection{Reduced Euclidean action and the counting of negative modes}\label{sec:hessian}
The Canfora--Maeda spacetime is neither asymptotically flat nor asymptotically anti-de Sitter. We therefore enclose the black hole in a wall at
areal radius $R=\sqrt\lambda\,X$ \cite{York1986}, on which the field $F(R)$ is held fixed. An equilibrium is thermodynamically
stable if no small change of the state increases the total entropy. If the wall isolates the black hole (microcanonical ensemble), the
energy $E_{\rm BY}$ inside it (the Brown--York quasilocal energy, defined below) is fixed. Stability then requires the  black hole entropy
$S=\pi r_h^2/G$ to be a local maximum at fixed $E_{\rm BY}$. If the wall is in contact with a large heat bath at temperature
$T_R=1/\beta_R$ (canonical ensemble), energy can be exchanged. When the energy inside the wall increases by $\Delta E_{\rm BY}$, the entropy of the bath decreases by $\beta_R\,\Delta E_{\rm BY}$. Hence
\begin{equation*}
  \Delta S_{\rm tot} = \Delta S - \beta_R\,\Delta E_{\rm BY} = -\Delta I, \qquad I \equiv \beta_R E_{\rm BY} - S,
\end{equation*}
and stability requires $I$ to be a local minimum at fixed $\beta_R$, $R$ and $F(R)$ \cite{York1986,WhitingYork1988}.
We show in Appendix~\ref{app:reduced} that  $I$ is also the Euclidean action $I_E$ evaluated on configurations that satisfy the
Hamiltonian constraint. We
call an independent perturbation that increases the total entropy (in the canonical case, one that lowers $I$) a negative mode. We denote
the number of static negative modes by $\Nmic$ at fixed energy and by $\Ncan$ at fixed temperature. For Canfora--Maeda, modes that vary in
imaginary time do not change the verdict (Appendix~\ref{app:modes}).

The same conditions follow from the partition functions. Restricted to spherical hedgehog configurations that satisfy the
Hamiltonian constraint, on which $I_E = I$, the canonical partition function and the microcanonical density of states are
\cite{WhitingYork1988,BrownYork1993b,MarolfSantos2022b}
\begin{equation*}
  Z(\beta_R) = \int dx_h\,\mathrm{D}F\; e^{-I}, \qquad
  \nu(E) = \int dx_h\,\mathrm{D}F\; \delta(E-E_{\rm BY})\,e^{S}.
\end{equation*}
In $\nu$, the weight $e^{S}$  is the number of states of a configuration of energy $E$. In $Z$, the weight
$e^{-I}=e^{S-\beta_RE_{\rm BY}}$  is, up to a constant factor, the number of states of the configuration and the bath
together, since the bath loses the entropy $\beta_RE_{\rm BY}$. Both exponents are of order $S$. For $S\gg1$ each integral is
dominated by the stationary points of its exponent, and to leading order $\ln\nu=S$ and $\ln Z=-I$, evaluated on the black
hole. Expanding  to second order about this solution, a small change of the configuration carries the relative weight
$e^{\Delta S}$ at fixed $E_{\rm BY}$, and $e^{-\Delta I}=e^{\Delta S_{\rm tot}}$ with the bath. The black hole is then the most
probable configuration among its neighbors, and the Gaussian integral over small changes converges, only if every change lowers
$S$ at fixed $E_{\rm BY}$, or raises $I$ at fixed $\beta_R$. These are the maximum-entropy conditions stated above. Along a
negative mode the integral diverges, because nearby configurations carry exponentially more states than the black hole, which is
then not an equilibrium of the ensemble. When there is none, $\langle(\Delta E_{\rm BY})^2\rangle=\partial^2_{\beta_R}\ln Z
= T_R^2\,C_R$ is a variance and must be positive. A positive $C_R$ is thus a consequence of canonical stability, not a
proof of it.

For configurations that satisfy the Hamiltonian constraint \eqref{eq:constraint}, the Euclidean
Einstein--Skyrme action $I_E$, with its wall and horizon terms, is equal to $I$ (Appendix~\ref{app:reduced}). We therefore call $I$ the reduced Euclidean action. As a function of $x_h$ and $F$, and in our units, it reads
\begin{equation}
  I[x_h, F; \beta_R] = \beta_R E_{\rm BY} - \frac{\pi r_h^2}{G},\qquad
  \hat I \equiv \frac{G}{\pi\lambda}\,I = \frac{4X}{\Tt_R}\left(1 - \sqrt{1 - \frac{2\mu(X)}{X}}\right) - x_h^2,
  \label{eq:Ired}
\end{equation}
where $\Tt_R \equiv 4\pi\sqrt\lambda\,T_R$ and $E_{\rm BY} = (R/G)[1-\sqrt{N(R)}]$ is the Brown--York quasilocal energy\footnote{Equivalently, $I$  is $\beta_R$ times the free energy, $E_{\rm BY} - T_RS$. In vacuum, it is the generalized free energy of York \cite{York1986}, derived from
the action by Whiting and York \cite{WhitingYork1988}. Here it includes matter.}
\cite{BrownYork1993}.  Its stationary points are the static
Einstein--Skyrme black holes satisfying Tolman's law, $\Tt_R = \Tt_w/\sqrt{N(X)}$, where $\Tt_w \equiv \Tt/A(X)$ is the Hawking temperature measured in wall-normalized time (Appendix~\ref{app:reduced}).
Neither $\Tt_w$ nor $\Tt_R$ depends on the
normalization of $A$. For Canfora--Maeda,
$\Tt_w=\Tt$.

A static black hole can be perturbed in two independent ways. One changes its horizon radius $x_h$ and lets the profile follow
the static solutions. The other changes the profile $F(x)$ while $x_h$ is held fixed. We treat them in turn and then count the
negative modes of each.  First, consider changing the horizon radius along the one-parameter family of static solutions sharing the same wall data $(X, F(X))$. Stationarity gives
$d\mu(X) = \tfrac{1}{2}\Tt_w x_h\,dx_h$ and
\begin{equation}
  \frac{d^2\hat I}{dx_h^2}\bigg|_{\rm family} = \frac{G}{\pi\lambda}\,\frac{(dS/dx_h)^2}{C_R},\qquad
  C_R \equiv \frac{dE_{\rm BY}}{dT_R}.
  \label{eq:IxxR}
\end{equation}
The stability of the black hole against this perturbation is therefore determined by the sign of
the heat capacity $C_R$. For Canfora--Maeda,
\begin{equation}
  C_R = \frac{4\pi\lambda\xmin^2}{G}\,
  \frac{y^2(y^2-1)(w-y)(wy-1)}{w(3y^4 - 6y^2 - 5) + 2y(3-y^2)(1+w^2)},
  \label{eq:CR}
\end{equation}
where $w \equiv X/\xmin$. As $R\to\infty$, $C_R$ tends to $C$ of \eqref{eq:CMC}. At finite $X$, the sign of $C_R$ is
independent of $\alpha$. We find $C_R > 0$ for all cavities when $x_h < \sqrt{3}\,\xmin$, and for $X < X_c$ when
$x_h > \sqrt{3}\,\xmin$, with
\begin{equation}
  \frac{X_c}{\xmin} = \frac{3y^4 - 6y^2 - 5 + (y^2-1)^{3/2}\sqrt{9y^2-25}}{4y(y^2-3)} \xrightarrow{y\to\infty} \frac{3}{2}y.
  \label{eq:Rc}
\end{equation}
This limit recovers York's Schwarzschild value, $R_c \equiv \sqrt\lambda\,X_c = \tfrac{3}{2}r_h$ \cite{York1986}.

\begin{figure}[t]
  \centering
  \includegraphics[width=\textwidth]{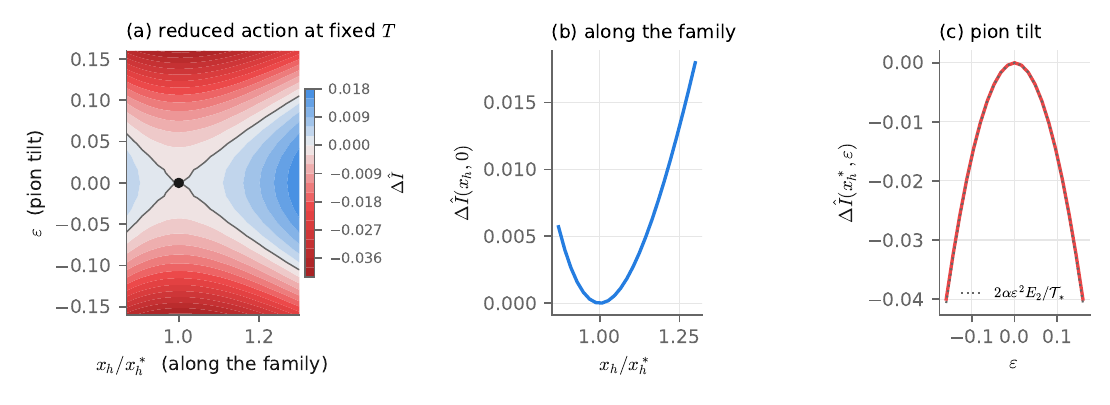}
  \caption{Reduced Euclidean action \eqref{eq:Ired} ($R\to\infty$) at fixed temperature around the benchmark
  Canfora--Maeda black hole ($\alpha=0.05$, $x_h^*=1.2\,\xmin$, $C>0$), for the change of profile
  $F = \pi/2 + \varepsilon\varphi_{1,9}$ of \eqref{eq:shell}. (a) The stationary point is a saddle (gray lines show $\Delta\hat I = 0$). (b) Along the black-hole family it is a minimum ($C>0$). (c) When the profile is changed at fixed $x_h$ it is a maximum,
  matching $2\alpha\varepsilon^2 E_2/\Tt_*$ (dotted).}
  \label{fig:landscape}
\end{figure}

Next, consider changing the profile at fixed horizon radius by including variations $\delta F(x)$ of the profile. Since $\hat I$ depends on $F$ only through $\mu(X)$ and
$\partial\hat I/\partial\mu(X) = 4/(\Tt_R\sqrt{N(X)}) = 4/\Tt_w$, expanding \eqref{eq:Ired} around Canfora--Maeda with
\eqref{eq:DeltaM} gives a Hessian without mixed terms, because $\Delta\mu_A$ is even in $\delta F$,
\begin{equation}
  \hat I(x_h^*+\delta x,\,\tfrac{\pi}{2}+\delta F) = \hat I_*
  + \frac{1}{2}\frac{G}{\pi\lambda}\,\frac{(dS/dx_h)^2}{C_R}\,\delta x^2 + \frac{2\alpha}{\Tt_*}\,E_2[\delta F] + \dots
  \label{eq:Hessian}
\end{equation}
with $\Tt_* \equiv \Tt(x_h^*)$, and
$E_2[\delta F] = \langle\xi,\HCM\xi\rangle$ for $\xi=\sqrt u\,\delta F$.
The first term is
governed by the heat capacity. The second is the energy of
the change of profile, governed by the pulsation operator $\HCM$. The heat capacity carries no information  about it (Fig.~\ref{fig:landscape}).

For a general hedgehog black hole $F_0$ depends on $x$, and a change of the horizon radius also pulls on the
profile. Let $F_0+\delta F_*(\delta x)$ be the static profile of the black hole with horizon radius $x_h+\delta x$ and the same wall
data, and write the actual profile as $F_0+\delta F_*(\delta x)+\delta\tilde F$. In the variables $\delta x$ and $\delta\tilde F$ the mixed
term disappears (Appendix~\ref{app:modes}), and the action again splits into two terms,
\begin{equation}
  \Delta\hat I = \frac{1}{2}\frac{G}{\pi\lambda}\,\frac{(dS/dx_h)^2}{C_R}\,\delta x^2
  + \frac{2\alpha}{\Tt}\,\langle\tilde\xi, H\tilde\xi\rangle,
  \label{eq:twoblocks}
\end{equation}
with $\tilde\xi = \sqrt{u_0}\,\delta\tilde F$. This is Poincar\'e's method of
linear series \cite{Katz1978,Sorkin1981,Sorkin1982}. The second term, given by
the pulsation operator $H$, is specific to hairy black holes.

In the microcanonical ensemble, $E_{\rm BY}$, and hence $\mu(X)$, is held fixed together with $F(X)$. Time evolution respects these conditions:  with $F(X)$ fixed, the second equation in \eqref{eq:td_einstein} gives $\mu_\tau(X)=0$, so a radial perturbation evolves at constant $E_{\rm BY}$. Fixed $\mu(X)$ forces $0 = \tfrac{1}{2}\Tt_w x_h\,\delta x + \Delta\mu_A$. Thus, a change of profile that lowers the mass at fixed area must be compensated by a larger horizon.  Using $\Tt_w = 4\pi\sqrt\lambda\,T_w$ and
$\Delta M_A = (\sqrt\lambda/G)\Delta\mu_A$, we find
\begin{equation}
  \Delta S\big|_{E_{\rm BY}} = -\frac{\Delta M_A}{T_w}
  = -\frac{2\pi\lambda\alpha}{G\,\Tt}\,\langle\xi, H\xi\rangle + O(\delta F^3).
  \label{eq:DeltaS_mic}
\end{equation}
The entropy at fixed energy increases precisely for the changes of profile with $\langle\xi, H\xi\rangle < 0$, independently of $C_R$.

The appearance of $\langle\xi,H\xi\rangle$ in both \eqref{eq:twoblocks} and
\eqref{eq:DeltaS_mic} links dynamics to thermodynamics.
Let $H\xi_k=\sigma_k^2\xi_k$ with $\xi_k(X)=0$ and $\int d\rho\,\xi_k^2=1$, and let $c_k$ be the coefficients of
$\xi$ in these eigenfunctions. Then
\begin{equation*}
  \langle\xi,H\xi\rangle = -\sum_{k=0}^{\Ndyn-1}|\sigma_k|^2c_k^2 \;+\; (\text{non-negative continuum}).
\end{equation*}
Since the kinetic term in \eqref{eq:Lred} is positive outside the horizon and
$H$ is self-adjoint, each negative term corresponds to a growing mode,
and there are $\Ndyn$ of them.
The spatial profile $\xi_k$ of the mode that grows as
$e^{|\sigma_k|\tau}$, taken as time-symmetric ($\partial_\tau\delta F=0$) initial data,  therefore increases the entropy at fixed energy by
$\Delta S = (2\pi\lambda\alpha/G\,\Tt)\,|\sigma_k|^2c_k^2$ (when released from rest it evolves as $\cosh(|\sigma_k|\tau)$, whereas in the purely growing mode $e^{|\sigma_k|\tau}$ the positive kinetic energy cancels the negative potential energy).

The negative modes can now be counted.
At fixed energy the horizon
radius cannot change at first order, only $\langle\xi,H\xi\rangle$ remains, and $\Nmic=\Ndyn$. At fixed temperature the horizon radius is
free as well, and its term in \eqref{eq:twoblocks} adds one negative mode if $C_R<0$. Therefore
\begin{equation}
  \Ncan(X) = \Ndyn(X) + \Theta(-C_R),\qquad \Nmic(X) = \Ndyn(X),
  \label{eq:counts}
\end{equation}
with $\Theta$ the Heaviside step function.
Two conclusions follow.
\begin{itemize}
\item $C_R > 0$ is \emph{necessary but not sufficient} for canonical local stability, which requires $\Ndyn = 0$ as well;
\item the sign of $C$ is \emph{neither necessary nor sufficient} for dynamical (microcanonical) stability.
\end{itemize}
For Canfora--Maeda the term in $\delta F$ is also that of the full Euclidean action, because $\delta T_{\mu\nu}=0$ decouples the pion
from the metric. That the term in $\delta x$ likewise carries over to the full action is known for Schwarzschild in a cavity
\cite{GregoryRoss2001,MarolfSantos2022}, and we verified it numerically for static, spherically symmetric perturbations
of Canfora--Maeda; the instability and $\Nmic=\Ndyn$ do not depend on it.

\begin{figure}[t]
  \centering
  \includegraphics[width=0.70\textwidth]{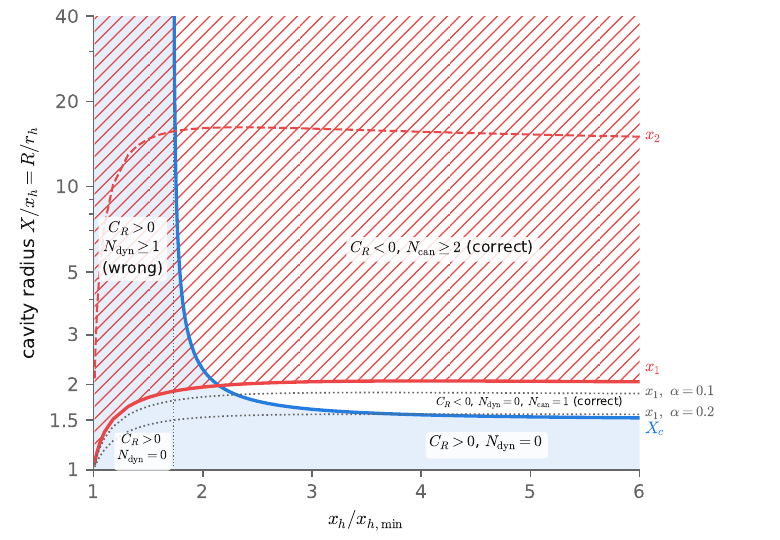}
  \caption{Canfora--Maeda black hole in a cavity of radius $X/x_h = R/r_h$ with $F=\pi/2$ on the wall. In the shaded region $C_R>0$,
  bounded by $X_c$ of \eqref{eq:Rc} ($\alpha$-independent, with vertical asymptote at $x_h=\sqrt{3}\,\xmin$, dotted). In the hatched region $\Ndyn(X)\ge 1$, above $x_1$ (solid for $\alpha=0.05$, dotted for
  $\alpha=0.1,0.2$). The dashed line is $x_2$. Region labels refer to $\alpha=0.05$ and count static radial hedgehog modes. ``Wrong''
  marks $C_R>0$ with a radial growing mode; ``correct'' marks $C_R<0$ (canonically unstable). Below $x_1$ the hole is radially stable, and where $C_R>0$ it is also canonically stable in this sector.}
  \label{fig:cavity}
\end{figure}

In a cavity with $F(X)=\pi/2$ on the wall, Canfora--Maeda is radially stable only for $X < x_1 < 2.305\,x_h$
(Fig.~\ref{fig:cavity}). For every larger cavity $\Ndyn(X) \ge 1$, growing asymptotically as $(s/\pi)\ln(X/x_1)$. Thus,
wherever $X>x_1$ and $C_R > 0$, the heat capacity wrongly predicts stability. As $X\to\infty$ the tail \eqref{eq:tail} drives $\Ndyn$ and $\Ncan$ to infinity on both sides of $x_h = \sqrt3\,\xmin$.

\subsection{The asymptotically flat Bizo\'n--Chmaj family}\label{sec:BC}
\begin{figure}[t]
  \centering
  \includegraphics[width=\textwidth]{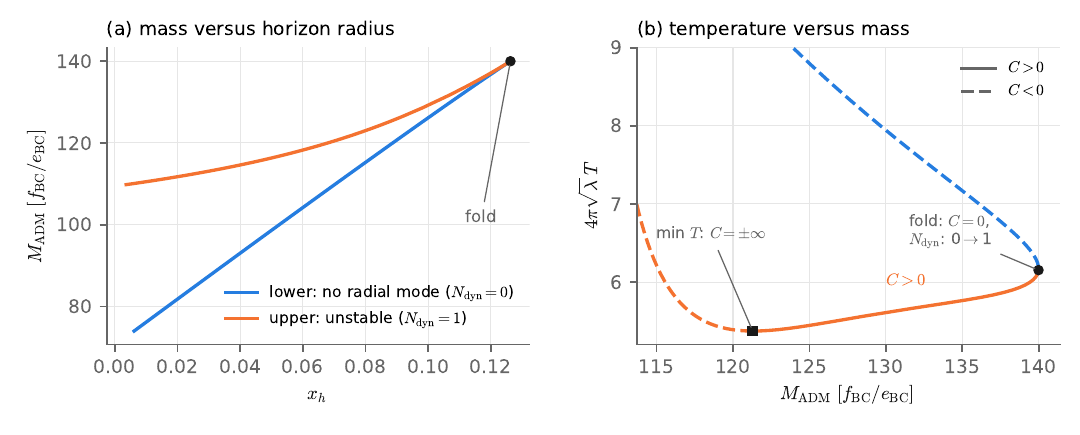}
  \caption{Heat capacity and radial stability along the Bizo\'n--Chmaj family at $\alpha = 0.01$ (masses in units of
  $f_{\rm BC}/e_{\rm BC} = \fpi/(2e)$, i.e.\ $M_{\rm ADM} = 4\pi\mu/\alpha$). The lower branch ($\Ndyn=0$) is blue and the
  upper branch ($\Ndyn=1$) is orange. In (b), solid denotes $C>0$ and dashed $C<0$. At the fold (dot) $C=0$ and $\Ndyn$ changes; at
  the temperature minimum (square) $C=\pm\infty$ and $\Ndyn$ does not change.}
  \label{fig:BC}
\end{figure}

The asymptotically flat Skyrme black holes \cite{Droz1991,Bizon1992,HDS1992} provide a control with an unambiguous ADM
mass. At $\alpha = 0.01$, two branches meet at a fold $x_{h,\max} = 0.12629$ ($M_{\rm ADM} = 139.99\,f_{\rm BC}/e_{\rm
BC}$), where $\Ndyn$ jumps from $0$ to $1$ and $C$ passes through zero, while the temperature has a minimum on the upper
branch at $x_h = 0.07347$ ($M_{\rm ADM} = 121.32\,f_{\rm BC}/e_{\rm BC}$), where $C$ changes sign through infinity and
$\Ndyn$ does not change (Fig.~\ref{fig:BC}), as the method of linear series requires. The fold and the sign changes of $C$
were found via catastrophe theory in Refs.~\cite{MTTM1994,TMT1995}. In their heat-bath analysis, Torii, Maeda and
Tachizawa treat the Helmholtz free energy as a potential of a single variable along the family \cite{TMT1995}. At an
equilibrium its second derivative has the sign of $1/C$ [Eq.~\eqref{eq:IxxR}], so its minima are exactly the $C>0$ segments.
Because the lower (high-entropy) branch has $C<0$ throughout, these minima lie on dynamically unstable branches, namely the upper
Bizo\'n--Chmaj branch for Skyrme black holes, and the colored black holes, all radially unstable, in the Yang--Mills case.
Equation~\eqref{eq:counts} adds the negative mode of the profile at fixed horizon radius and gives $\Ncan = 1$ on the $C>0$ upper segment, a saddle.
\citet{TMT1995} themselves noted that catastrophe theory follows only selected modes, so that a branch found stable need not
be stable against all perturbations.

The radial modes show how stability is lost at the fold. Damped radial modes are regular on the slices from the future horizon to null infinity as well (Sec.~\ref{sec:local}), so both branches can be treated in the same way. With time dependence $e^{\gamma\tau}$, the fundamental radial mode of the lower branch is a damped oscillation, with $\gamma=-0.0990\pm0.5438\,i$ at $x_h=0.1$. We computed this value on the hyperboloidal slices, and the ringdown of a pulse reproduces it both on those slices and on slices of constant $\tau$. Just before the fold the conjugate pair meets on the negative real axis and splits into two purely damped modes; one of them passes through $\gamma=0$ at the fold and becomes the growing mode of the upper branch. This is the same onset as in the Canfora--Maeda cavity when the wall passes $x_1$ (Sec.~\ref{sec:local}), here without a wall and with the metric perturbed.

We verified \eqref{eq:counts} directly, by placing Bizo\'n--Chmaj black holes in cavities at $X=3$
and $X=10$ with fixed $F(X)$ and diagonalizing the full Hessian of \eqref{eq:Ired} in $x_h$ and $N_B = 6$, $12$, $16$ profile modes of
\eqref{eq:BCbasis} (Appendix~\ref{app:numerics}). On the
lower branch at $x_h=0.1$ ($C_R<0$, $\Ndyn=0$) we find $1$ negative eigenvalue; on the upper branch at $x_h=0.1$ ($C_R>0$,
$\Ndyn=1$) we find $1$ (a saddle); and on the upper branch at $x_h=0.05$ ($C_R<0$, $\Ndyn=1$) we find $2$, for every $N_B$
and both cavities. Table~\ref{tab:count} collects the counts.

Non-Abelian Proca black holes provide a further example of the caveat noted by Torii et al.~\cite{TMT1995}: they expected their high-entropy branch to be stable,
by analogy with the Skyrme case. We verify that every asymptotically flat one-node solution \cite{GMO1993} we constructed has at
least one growing mode in the spherically symmetric sphaleronic sector, and those on the high-entropy branch at least two.
On that branch the mechanism is the same, an attractive $-2/r^2$ against the Hardy constant $1/4$, now acting on the longitudinal
mode of the vector field (Appendix~\ref{app:proca}).

\begin{table}[t]
\centering
\caption{Heat capacity and static, spherically symmetric negative-mode counts for $X\to\infty$. BC stands for Bizo\'n--Chmaj
($\alpha=0.01$) and CM for Canfora--Maeda. For BC the entries follow from $\Ndyn$ of the asymptotically flat family and the sign
of $C$ through \eqref{eq:counts}; the direct Hessian counts at $X=3$ and $X=10$ (Sec.~\ref{sec:BC}) agree. The last two
columns state whether the sign of $C$ gives the right verdict for canonical stability ($\Ncan = 0$) and dynamical
stability ($\Ndyn = 0$).}
\label{tab:count}
\vspace{4pt}
\begin{tabular}{lccccc}
\toprule
black hole & $C$ & $\Ndyn=\Nmic$ & $\Ncan$ & right (can.) & right (dyn.) \\
\midrule
Schwarzschild & $<0$ & $0$ & $1$ & yes & no \\
BC, lower branch & $<0$ & $0$ & $1$ & yes & no \\
BC, upper, $0.0735<x_h<0.1263$ & $>0$ & $1$ & $1$ & no & no \\
BC, upper, $x_h<0.0735$ & $<0$ & $1$ & $2$ & yes & yes \\
CM, $x_h<\sqrt3\,\xmin$ & $>0$ & $\infty$ & $\infty$ & no & no \\
CM, $x_h>\sqrt3\,\xmin$ & $<0$ & $\infty$ & $\infty$ & yes & yes \\
\bottomrule
\end{tabular}
\end{table}

\subsection{Non-conserved charges, when \texorpdfstring{$C>0$}{C > 0} works, and \texorpdfstring{$SU(N)$}{SU(N)}}
In Reissner--Nordstr\"om, Gauss's law protects the $Q^2/r^2$ term, so near-extremal black holes with $C>0$ minimize the
mass at fixed charge and area. In Canfora--Maeda, the $\alpha/x^2$ term is the angular Skyrme energy $\sin^4 F/x^2$; it is
not a conserved charge because $\pi_2(S^3)=0$ allows the equator map to unwind. A gauge-theory counterpart is the
magnetically charged Reissner--Nordstr\"om black hole in Einstein--Yang--Mills--Higgs theory, whose $1/r^2$ term is also
fixed by the coupling. Its radial non-Abelian perturbation sees an attractive $-N/r^2$ term opposed only by the vector
mass, and black holes with horizons smaller than roughly the inverse vector mass are unstable against developing
non-Abelian hair \cite{LNW1992}. The sign of the angular second variation decides the matter in other self-interacting
hair as well. In non-Abelian Proca theory a quartic self-interaction can flip it on one branch of Wu--Yang
Reissner--Nordstr\"om black holes and make them radially stable \cite{Gomez:2023wei,RodriguezRuizGomez2026}, whereas the quartic Skyrme
term reinforces the equatorial maximum.

Equation~\eqref{eq:counts} also shows when $C>0$ can be trusted. First, the ensemble must be physical, with a heat bath
holding the temperature fixed (a cavity \cite{York1986} or anti-de Sitter space \cite{HawkingPage1983}), since isolated
black holes are microcanonical \cite{Hawking1976,LyndenBellWood1968}. Second, $C_R > 0$ certifies local canonical stability in the hedgehog sector
exactly when $\Ndyn = 0$, which must be established independently. For electrovacuum black holes it is supplied by Gauss's
law together with linear-stability results \cite{BBWY1990,MonteiroSantos2009}; hair removes it, just as non-uniqueness
breaks the correlated stability conjecture for hairy black branes \cite{FGM2005}. Neither uniqueness nor conserved charges
alone imply $\Ndyn = 0$; this number has to be computed.

The instability carries over directly to the SU($N$) black holes of Ref.~\cite{HenriquezBaez2026}, which generalize the Canfora--Maeda solution to an arbitrary number of flavors. There the Skyrme field is written in generalized Euler angles, $U=e^{F_1T_3}e^{F_2T_2}e^{F_3T_3}$, with $T_a$ the generators of the irreducible spin-$(N-1)/2$ representation of $su(2)$ (the maximal embedding), and the black hole is $F_1=-\varphi$, $F_2=2\theta$, $F_3=\varphi$. Because this representation is irreducible, the configurations cannot be reduced to the trivial $2\times2$ block embedding of SU(2), which is why Ref.~\cite{HenriquezBaez2026} calls them non-embedded; they nevertheless take values in the image of SU(2) under that representation. Its generators obey $[T_a,T_b]=\epsilon_{abc}T_c$ and $\mathrm{Tr}(T_aT_b)=-\tfrac12 a_N\delta_{ab}$ with $a_N=N(N^2-1)/6$, so every trace in \eqref{eq:action}, the quartic one included, acquires the factor $a_N$, and the matter action of any configuration in this image, time-dependent ones included, is $a_N$ times the SU(2) one. The map is $K\to a_N K$ with $\lambda$ unchanged, that is $\alpha\to a_N\alpha$, which reproduces the metric of Ref.~\cite{HenriquezBaez2026} ($K\kappa=2\alpha$ with $\kappa=8\pi G$). At $N=2$ the Euler-angle field and the equatorial hedgehog are both great two-spheres of the target $S^3$, related by a constant chiral rotation $U\to VUW^\dagger$ that leaves \eqref{eq:action} invariant, and the profile perturbation $F=\pi/2+\delta F$ becomes a tilt of that great sphere towards its poles. The spherical perturbations of Sec.~\ref{sec:instab} therefore have exact counterparts on the SU($N$) solutions, governed by the same equations with $\alpha\to a_N\alpha$, and since configurations in the image of SU(2) form a consistent truncation of the SU($N$) field equations, they are growing modes of the full SU($N$) theory. As the instability holds for every $0<\alpha<1/2$, the $\Lambda=0$ black holes of Ref.~\cite{HenriquezBaez2026} are unstable for every $N$ with $a_N\alpha<1/2$, which is their condition $1-K\kappa a_N>0$; perturbations that leave the image of SU(2) can only add negative modes.

\section{Conclusions}
Every Canfora--Maeda black hole is linearly unstable against spherically symmetric perturbations of its Skyrme field for
all $0 < \alpha < 1/2$ and $x_h > \xmin$. Because the Skyrme stress-energy tensor is stationary on this
background, linear pion perturbations decouple from the metric and see a strictly negative effective potential; the field slips off the equator of $S^3$, where its angular gradient energy is largest, like a rubber band
off the equator of a ball. A reflecting wall at $z_{\mathcal B}\,x_h \approx 2.3047725\,x_h$ already traps a
growing mode, and this constant, set by a hypergeometric zero, cannot be lowered. The existence of the instability is
therefore decided near the hole, the growth rate of the fastest mode is fixed within about ten horizon radii, and the
attractive $-c/\rho^2$ tail adds an infinite sequence of slower modes.

The heat capacity misses this instability because it measures only the second derivative of the action along the
one-parameter black-hole family, whereas the growing modes change the profile at fixed horizon radius. Solving the Hamiltonian constraint shows that
the mass at fixed horizon area is unbounded below, and the Hessian of the reduced Euclidean cavity action splits into a
part governed by $C_R$, for changes of the horizon radius along the family, and a part equal to the radial pulsation operator, for changes of the profile at fixed horizon radius. Within the spherical hedgehog sector,
the number of negative modes is $\Nmic = \Ndyn$ at fixed energy and, counting static modes of the reduced Euclidean action,
$\Ncan = \Ndyn + \Theta(-C_R)$ at fixed temperature. A positive heat capacity is therefore necessary but not sufficient for canonical stability of the reduced action, and neither necessary nor sufficient for dynamical stability. Thermodynamics itself
does not fail, because the condition that the entropy be a maximum at fixed energy detects every radially growing mode. What fails is simply using $C=dE/dT$ in its place.

\backmatter

\bmhead{Note added}
While this work was being completed, a manuscript appeared on the arXiv~\cite{FerreiraCastro2026} that computes the
quasinormal modes, quasi-resonances and quasibound states of a test massive scalar field on the fixed
Canfora--Maeda background. It does not treat the stability of the black hole.

\bmhead{Acknowledgments}
We thank An\i{}l Zengino\u{g}lu for pointing out the linear onset of the growth rate past the first node, for sharing his derivation and for suggesting horizon-penetrating hyperboloidal coordinates.

\begin{appendices}
\renewcommand{\theHequation}{app.\thesection.\arabic{equation}}

\section{Linear radial perturbations of general static hedgehogs}\label{app:linear}
Consider a general static hedgehog black hole $(F_0(x),\mu_0(x),A_0(x))$ solving \eqref{eq:bg}, and perturb it within
the spherically symmetric sector by
\begin{align}
  F(x,\tau) &= F_0(x) + \delta F(x)\,e^{i\sigma\tau},\nonumber\\
  \mu(x,\tau) &= \mu_0(x) + \delta\mu(x)\,e^{i\sigma\tau},\nonumber\\
  A(x,\tau) &= A_0(x) + \delta A(x)\,e^{i\sigma\tau}.
  \label{eq:pert_ansatz}
\end{align}
We now linearize the momentum constraint and the lapse factor equation in \eqref{eq:td_einstein} and obtain
\begin{equation}
  \delta\mu = \alpha N_0 u_0 F_{0,x}\,\delta F,\qquad
  \delta\!\left(\frac{A_x}{A}\right) = \frac{\alpha}{x}\Big(2u_0 F_{0,x}\,\delta F_x + u_{0,F} F_{0,x}^2\,\delta F\Big),
  \label{eq:constraints}
\end{equation}
where the subscript $0$ denotes the background, $u_0 \equiv u(x,F_0) = x^2 + 2\sin^2F_0$ and $N_0 \equiv 1 - 2\mu_0(x)/x$, and $u_{0,F} \equiv u_F(x,F_0)$. For $\sigma\neq0$ the first relation is the linearized $tr$ equation,
$i\sigma(\delta\mu - \alpha N_0u_0F_{0,x}\,\delta F) = 0$, and involves no integration constant. For static perturbations
($\sigma = 0$) the $tr$ equation is empty, and the linearized Hamiltonian constraint fixes $\delta\mu$ only up to a
homogeneous solution $c/A_0(x)$; since $\delta\mu(x_h) = \tfrac12 x_h N_{0,x}(x_h)\,\delta x_h$, the choice $c=0$ holds the
horizon radius fixed. With \eqref{eq:bg} and \eqref{eq:constraints} the linearized $tt$ and $\theta\theta$ Einstein
equations hold identically. In the linearized Skyrme equation $\delta A$ enters only through
$\delta(A_x/A)\,u_0A_0N_0F_{0,x}$, which \eqref{eq:constraints} expresses through $\delta F$, so $\delta A$ is eliminated and a
single closed equation for $\delta F$ remains. With the tortoise coordinate $\rho$ and canonical field $\xi$,
\begin{equation}
  \frac{d\rho}{dx} = \frac{1}{A_0 N_0},\qquad \delta F = \frac{\xi}{\sqrt{u_0}},
  \label{eq:tortoise}
\end{equation}
it takes the Schr\"odinger form \cite{Heusler1991,HDS1992,Bizon1992}
\begin{equation}
  H\,\xi \equiv -\frac{d^2\xi}{d\rho^2} + \veff(\rho)\,\xi = \sigma^2\xi,\qquad
  \veff = A_0^2 N_0^2\big(U_0 + \alpha U_1 + \alpha^2 U_2\big),
  \label{eq:schrod}
\end{equation}
where
\begin{align}
  U_0 &= \frac{1}{2Nu^2}\Big[u\,v_{FF} - \tfrac{1}{2}u_F v_F + \big(u u_{xx} - \tfrac{1}{2}u_x^2\big)N
         + \frac{u u_x}{x}(1-N)\Big], \label{eq:U0}\\
  U_1 &= \frac{1}{N x^2}\left(2x v_F F_x - \frac{v x u_x}{2u} - 2u F_x^2\right),\qquad
  U_2 = \frac{2}{N x^2}\,u v F_x^2. \label{eq:U12}
\end{align}
In \eqref{eq:U0} and \eqref{eq:U12}, all functions are evaluated on the background $(F_0,\mu_0,A_0)$, and $u_x = 2x$ and $u_{xx} = 2$. We call $H$ the pulsation operator.
It  is the Hamiltonian of the one-dimensional Schr\"odinger problem \eqref{eq:schrod}, with $\sigma^2$ in the
role of the energy. It should not be confused with the Hamiltonian of the Einstein--Skyrme system or with the Hamiltonian constraint in
\eqref{eq:bg}. The operator $H$ acts on normalizable functions, $\int d\rho\,\xi^2<\infty$, on the
exterior of the black hole, which extends from $\rho=-\infty$ at the horizon to infinity or to a reflecting wall at $x=X$, where
$\xi(X)=0$. Every static hedgehog black hole has its own $H$ and $\veff$, fixed by $(F_0,\mu_0,A_0)$.

\setcounter{equation}{0}
\section{Derivation of the energy principle}\label{app:energy}
This appendix proves the energy principle: the second-order change in the mass at fixed horizon area under a perturbation of the scalar profile, $F=F_0+\varepsilon\varphi$, is the quadratic form $\langle\xi,H\xi\rangle$ of the pulsation operator $H$ of the background.

Let the background be $(F_0,\mu_0,A_0)$. We perturb the profile at fixed $x_h$,  $F=F_0+\varepsilon\varphi$,
with $\varphi=0$ at the outer boundary $X$, and expand $\mu = \mu_0 + \varepsilon\mu_1 + \varepsilon^2\mu_2$.
Since $N(x_h)=0$ means $\mu(x_h)=x_h/2$, fixing $x_h$ gives $\mu_n(x_h)=0$ for $n\geq 1$.

At first order in $\varepsilon$, the constraint in \eqref{eq:bg} is solved by $\mu_1 = \alpha N_0 u_0 F_{0,x}\varphi$, in agreement with \eqref{eq:constraints}.  The first variation of the mass at fixed area vanishes, because $N_0(x_h)=0$ and $\varphi(X)=0$ \cite{SudarskyWald1992}.
At second order the response of the metric adds terms to the energy of the perturbation $\varphi$. They are the same terms that this response
produces in the general effective potential \eqref{eq:schrod}, up to a total derivative that vanishes at the horizon and at
$X$. To see this, we use the Hamiltonian constraint in \eqref{eq:bg}. Its terms in $\mu_2$ combine, through $A_{0,x}/A_0 = \alpha u_0F_{0,x}^2/x$, into
$(A_0\mu_2)_x = A_0\,\mathcal Q_2[\varphi]$, with
\begin{multline}
  \mathcal Q_2 = \frac{\alpha}{2}\Big[N_0u_0\varphi_x^2
  + 2N_0F_{0,x}\Big(u_{0,F} - \frac{2\alpha u_0^2F_{0,x}}{x}\Big)\varphi\varphi_x
  \\+ \Big(\tfrac12 N_0u_{0,FF}F_{0,x}^2 + \tfrac12 v_{0,FF} - \frac{2\alpha N_0u_0u_{0,F}F_{0,x}^3}{x}\Big)\varphi^2\Big].
  \label{eq:Q2}
\end{multline}
Now set $\xi = \sqrt{u_0}\,\varphi$. The $\varphi_x^2$ terms of $A_0\mathcal Q_2$ and of $\tfrac{\alpha}{2}A_0N_0\xi_x^2$ are
identical, so their difference has the form $c_1\varphi\varphi_x + c_0\varphi^2$. Inserting $\veff$ from
\eqref{eq:schrod}--\eqref{eq:U12} and eliminating $\mu_{0,x}$, $A_{0,x}$, $F_{0,xx}$ and their derivatives with
\eqref{eq:bg}, one finds $c_0 = \tfrac{1}{2}c_{1,x}$, that is, the exact identity
\begin{equation}
      A_0 \mathcal Q_2[\varphi] - \frac{\alpha}{2}\left(A_0 N_0\xi_x^2 + \frac{\veff}{A_0 N_0}\,\xi^2\right) = \big(j\,\varphi^2\big)_x, \label{eq:EPidentity}
\end{equation}
with
\begin{equation}
  j = \frac{c_1}{2} = -\frac{\alpha A_0 N_0}{2x}\Big(x^2 - x\sin 2F_0\,F_{0,x} + 2\alpha u_0^2 F_{0,x}^2\Big).
\end{equation}
Thus,
\begin{equation}
  \int_{x_h}^{X} (A_0\mu_2)_x dx = A_0(X)\mu_2(X) = \int_{x_h}^{X} A_0\mathcal Q_2 dx .
\end{equation}
The boundary term $j\,\varphi^2$ in \eqref{eq:EPidentity} vanishes at the horizon ($j\propto N_0$) and at the outer boundary ($\varphi = 0$ on a cavity wall, or $x\varphi^2\to 0$ for finite-energy perturbations at infinity). Integrating \eqref{eq:EPidentity} from $x_h$ to $X$, the change in the mass at fixed horizon area is
\begin{equation}
   A_0(X)\,\Delta\mu_A =  \frac{\alpha}{2}\,\varepsilon^2\langle\xi, H\xi\rangle + O(\varepsilon^3),\qquad
  \langle\xi, H\xi\rangle = \int_{-\infty}^{\rho(X)} d\rho\,\big(\xi_\rho^2 + \veff\xi^2\big).
  \label{eq:energy_principle}
\end{equation}
Here $H$ and $\veff$ are the
general operator and potential \eqref{eq:schrod} of the background considered, with $\xi(X)=0$. Both sides are homogeneous of degree one in
the normalization of $A_0$ ($\veff \propto A_0^2$); with $A_0(\infty) = 1$ as in \eqref{eq:thermo_units} and $X\to\infty$,
$\Delta\mu_A = \tfrac{\alpha}{2}\varepsilon^2\langle\xi,H\xi\rangle$.

\section{Sharpness of the bound}\label{app:sharp}
Here we show that $\sup x_1/x_h = z_{\mathcal B}$ in \eqref{eq:x1bound}. In the double limit $\alpha\to 0$,
$x_h\to 0$ with $\alpha/x_h^2 \to 0$ (equivalently $y\to\infty$ and $x_h\to 0$), the inner horizon $x_- = x_h/y^2$ drops out,
$N \to 1-1/z$, and $x_h E_2 \to 2\mathcal B + O(x_h^2)$. The coefficients of the zero-energy equation then converge
uniformly on $[1, z_{\mathcal B}+\delta]$, so its solution regular at $z=1$ converges to $\psi_{\mathcal B}$, whose zero at
$z_{\mathcal B}$ is simple; hence $x_1/x_h \to z_{\mathcal B}$. Both conditions are needed. At fixed $y$ the inner horizon
stays comparable to $x_h$, and $x_1/x_h$ remains well below the bound however small $\alpha$ is.
Similarly $x_1/x_h \to z_{\mathcal A}$ as $\alpha\to0$, $x_h\to\infty$, where $y\to\infty$ automatically because
$\xmin\to 0$.

\section{Derivation of the reduced Euclidean action}\label{app:reduced}

This appendix proves that the reduced action $I=\beta_R E_{\rm BY}-\pi r_h^2/G$ equals the Euclidean Einstein--Skyrme action when the Hamiltonian constraint holds, and then shows that its stationary points are the solutions of the field equations.

We work on the Euclidean section
$ds^2 = A^2 N\,d\tau_E^2 + dr^2/N + r^2 d\Omega^2$ where $\tau_E = it$. The functions $A(r)$, $m(r)$ and $F(r)$ are static but otherwise arbitrary. The horizon is at $r=r_h$, where $N(r_h)=0$ and $\tau_E$ has an arbitrary period $\beta$. At a wall of areal radius $R$ we hold fixed the local period
$\beta_R = \beta A(R)\sqrt{N(R)}$ and $F(R)$.

The action $I_E$ is the Euclidean Einstein--Skyrme
action, including the Gibbons--Hawking wall term subtracted against flat space \cite{GibbonsHawking1977,BrownYork1993}. We evaluate it in  three steps:
\begin{itemize}
\item For the bulk term, the integrand splits into a constraint term and a total derivative: $\sqrt{g}\,(-R_g/16\pi G + \mathcal L_E) = \sin\theta\,[A r^2(G^{\tau_E}{}_{\tau_E} + 8\pi G\mathcal L_E)/8\pi G +
  \partial_r\mathcal D]$, where $R_g$ is the Euclidean Ricci scalar, $\mathcal L_E = -T^{\tau_E}{}_{\tau_E}$ is the static matter
  energy density, and $\mathcal D = [r^2 N A_r + G A(m - r m_r)]/8\pi G$. Up to the total derivative $\partial_r\mathcal D$, the lapse factor $A$ (and equivalently the lapse $A\sqrt{N}$ at fixed $m$) multiplies only the Hamiltonian
  constraint.
\item At the wall, adding  the Gibbons--Hawking term to $4\pi\beta\mathcal D(R)$  gives $\beta_R E_{\rm BY}$, where  $E_{\rm BY} = (R/G)[1 - \sqrt{N(R)}]$ is the Brown--York quasilocal energy.
\item At the horizon, $-4\pi\beta\mathcal D(r_h) = -\beta A(r_h) N'_h r_h^2/(4G)$, with $N'_h \equiv (\partial N/\partial
  r)_{r_h}$; adding the Gauss--Bonnet curvature of the conical tip at general $\beta$, $-(r_h^2/4G)(4\pi - \beta A(r_h)
  N'_h)$, leaves $-\pi r_h^2/G$ for every $\beta$ \cite{BTZ1994}.
\end{itemize}
When the Hamiltonian constraint \eqref{eq:constraint} holds, the constraint term in the
bulk vanishes. Only the wall and horizon contributions remain, so that $I_E = I$, with
$I$ given by \eqref{eq:Ired}. This holds for any $\beta$, including configurations with
a conical tip. Solving the constraint eliminates the lapse factor and fixes the
spatial conformal factor \cite{WhitingYork1988}, so the conformal-factor problem of Euclidean gravity does not arise on this surface.

We now locate the stationary points of \eqref{eq:Ired}. Since the action depends on $F$ only through $\mu(X)$,
\begin{equation*}
  \delta\hat I = \frac{4}{\Tt_R\sqrt{N(X)}}\,\delta\mu(X) - 2x_h\,\delta x_h .
\end{equation*}
To find $\delta\mu(X)$, let $A \propto e^{\Phi}$ be the lapse factor defined by the second
equation in \eqref{eq:bg}. The linearized constraint is the off-shell identity
$(A\,\delta\mu)_x = -\alpha\,\delta F\,\mathcal E[F] + (\alpha A u N F_x\,\delta F)_x$, where  $\mathcal E[F] \equiv (AuNF_x)_x - \tfrac{A}{2}(u_F N F_x^2 + v_F)$. We integrate from $x_h$ to $X$. The boundary term vanishes at the horizon, where $N=0$,
and at the wall, where $\delta F=0$. The horizon condition $\mu(x_h)=x_h/2$ implies
$
  2\delta\mu(x_h) = x_h N_x(x_h)\,\delta x_h
$. Using $\Tt_w = A(x_h)N_x(x_h)/A(X)$, we obtain
\begin{equation*}
  \delta\mu(X) = \frac{1}{2}\,x_h \Tt_w\,\delta x_h
  - \frac{\alpha}{A(X)} \int_{x_h}^{X} \delta F\,\mathcal E[F]\,dx .
\end{equation*}
The total first variation of the action is then
\begin{equation*}
  \delta\hat I = 2x_h\left(\frac{\Tt_w}{\Tt_R\sqrt{N(X)}} - 1\right)\delta x_h
  - \frac{4\alpha}{\Tt_R\sqrt{N(X)}\,A(X)} \int_{x_h}^{X} \delta F\,\mathcal E[F]\,dx .
\end{equation*}
 Arbitrary variations of $F$ give the static Skyrme equation, $\mathcal E[F]=0$, while
variations of $x_h>0$ give Tolman's law, $\Tt_R = \Tt_w/\sqrt{N(X)}$.

In the large-cavity limit $R\to\infty$, the reduced action expands as
\begin{equation*}
  I = \beta_R\,\frac{R}{G}\big(1-\sqrt{1-2\alpha}\big) + \frac{\beta_R M}{\sqrt{1-2\alpha}} - \frac{\pi r_h^2}{G} + O(R^{-1}).
\end{equation*}
The linear divergence depends only on the fixed wall data $(R,\beta_R,\alpha)$ (and is removed by subtracting the conical reference
$K_0^{\rm mon} = (2/R)\sqrt{1-2\alpha}$ instead of $2/R$), while $\beta_R/\sqrt{1-2\alpha}\to\beta$, so $C_R \to C$ of
\eqref{eq:CMC} and $d^2\hat I/dx_h^2 \to 2(3\xmin^2 - x_h^2)/(x_h^2 - \xmin^2)$.

\setcounter{equation}{0}
\section{Negative modes}\label{app:modes}
\subsection{Coupled changes of horizon radius and profile}
Consider a static hedgehog black hole $(x_h^*, F_0)$ and perturb both the horizon radius and the profile, keeping the profile fixed at the wall, $\delta F(X) = 0$. Since the background is a stationary point of $\hat I$, to second order
\begin{equation}
  \Delta\hat I = \hat I(x_h^*+\delta x, F_0+\delta F)- \hat I(x_h^*, F_0)= \frac{1}{2}\,a\,\delta x^2 + \langle b,\delta F\rangle\,\delta x
  + \frac{1}{2}\langle\delta F, \mathcal M\,\delta F\rangle,
  \label{eq:general_Hessian}
\end{equation}
where $a \equiv (\partial^2\hat I/\partial x_h^2)_{F_0}$, $b$ is the mixed second derivative, and
$\mathcal M \equiv \delta^2\hat I/\delta F^2$ is the second derivative with respect to the profile at fixed $x_h$. The mixed term is present
whenever $F_0$ depends on $x_h$, because a change of the horizon radius then also pulls on the profile. As for two coupled oscillators, it can be removed by completing the
square.
\begin{enumerate}
\item For the profile term, since $\partial\hat I/\partial\mu(X) = 4/\Tt_w$ (and $\delta\mu_1 = \alpha N_0 u_0 F_{0,x}\,\delta F$ vanishes at the wall where $\delta F(X) = 0$, so $\partial^2\hat I/\partial\mu(X)^2$ does not contribute at second order), the energy principle
  \eqref{eq:energy_principle} identifies $\mathcal M$ with the pulsation operator,
  \begin{equation}
    \frac{1}{2}\langle\delta F, \mathcal M\,\delta F\rangle = \frac{4}{\Tt_w}\,\Delta\mu_A
    = \frac{2\alpha}{\Tt}\,\langle\xi, H\xi\rangle, \qquad \xi = \sqrt{u_0}\,\delta F,
  \end{equation}
where $u_0 = x^2 + 2\sin^2F_0$,
  $H$ is the operator \eqref{eq:schrod} evaluated on the same background,
 and $\Tt = A_0(X)\,\Tt_w$ is the Hawking temperature in the clock of $H$. The ratio $\langle\xi,H\xi\rangle/\Tt$ is independent of how $A_0$ is normalized. Because $2\alpha/\Tt > 0$, $\mathcal M$ has as many negative directions as $H$ on $(x_h,X)$ with $\xi(X)=0$, namely
$\Ndyn(X)$ (the number of nodes $x_k < X$ of the static perturbation bounded at the horizon).
\item For the mixed term, let $\delta F_*\equiv(\partial F_{\rm eq}/\partial x_h)\,\delta x$ be the change of the static profile with the same wall data when the horizon radius changes by $\delta x$. It satisfies $\mathcal M\delta F_*=-b\,\delta x$, which makes \eqref{eq:general_Hessian} stationary in $\delta F$, and exists away from the cavity sizes $X=x_k$ (at which $\mathcal M$ has a zero mode and the cavity family has a fold in $x_h$, reducing to the asymptotically flat fold as $X\to\infty$); we use it instead of $\mathcal M^{-1}b$, since $\mathcal M$, like $H$, has continuous spectrum down to zero on the horizon side. Measured from it, $\delta\tilde F\equiv\delta F-\delta F_*$, the two variations decouple exactly,
\begin{equation}
  \Delta\hat I=\tfrac12\big(a-\langle b,\mathcal M^{-1}b\rangle\big)\delta x^2+\tfrac12\langle\delta\tilde F,\mathcal M\,\delta\tilde F\rangle,\qquad a-\langle b,\mathcal M^{-1}b\rangle\equiv a+\langle b,\delta F_*\rangle/\delta x ,
  \label{eq:schur}
\end{equation}
where $a-\langle b,\mathcal M^{-1}b\rangle$ is formal shorthand for the Schur complement $a+\langle b,\delta F_*\rangle/\delta x$. The coefficients $a$ and $b$ depend on how profiles on the domains $(x_h,X)$ and $(x_h+\delta x,X)$ are identified, but the coefficient of $\tfrac12\delta x^2$ does not: under $\delta F\to\delta F+v\,\delta x$ one has $a\to a+2\langle b,v\rangle+\langle v,\mathcal M v\rangle$ and $b\to b+\mathcal M v$, which leave it unchanged. For $\delta\tilde F=0$ one moves along the family of equilibria, so it must be the one in \eqref{eq:IxxR}, $\frac{G}{\pi\lambda}(dS/dx_h)^2/C_R$. The counts refer to perturbations of finite quadratic action (finite $\langle\xi,H\xi\rangle$); $\delta F_*$ does not vanish at the horizon, where the pulsation norm diverges, and the cut-off argument of Appendix~\ref{app:norm} applies.
\item The action is now a sum of two independent pieces, whose negative directions can
  be counted separately: $\Ndyn(X)$ from the profile plus $1$ from the horizon radius when $C_R < 0$. By Sylvester's law of inertia, the total does not depend on the
  variables used.
\end{enumerate}

For Canfora--Maeda $b = 0$ from the start, by reflection symmetry about the
  equator.

\subsection{Non-static modes and choice of norm}\label{app:norm}
At temperature $T$ the Euclidean fields are periodic in imaginary time with period $1/T$, and their
Fourier components are the Matsubara modes \cite{Matsubara1955}. For Canfora--Maeda, $\delta T_{\mu\nu} = 0$ also for $\tau_E$-dependent
perturbations, giving the quadratic Euclidean matter action
\begin{equation}
  \hat I_2[\delta F] = \frac{\alpha}{2\pi}\int_0^{4\pi/\Tt} d\tau_E\int d\rho\,
  \big(\xi_{\tau_E}^2 + \xi_\rho^2 + \vCM\,\xi^2\big),
  \label{eq:Imatsubara}
\end{equation}
with $\tau_E$ in units of $\sqrt\lambda$ and $\xi = \sqrt{u}\,\delta F$, $u = x^2+2$, as in \eqref{eq:tortoise}. The perturbation is periodic in
$\tau_E$ with period $4\pi/\Tt = 2\pi/\kappa_H$ (the inverse temperature in units of $\sqrt\lambda$), so it is a sum of Matsubara modes $\cos(n\kappa_H\tau_E)\,\xi_k(\rho)$ and
$\sin(n\kappa_H\tau_E)\,\xi_k(\rho)$, where $\HCM\,\xi_k = \sigma_k^2\xi_k$ and $n = 0,1,2,\dots$ In \eqref{eq:Imatsubara} the
$\tau_E$ derivative contributes $n^2\kappa_H^2$ and the other two terms contribute $\sigma_k^2$. Each mode therefore has
eigenvalue $\sigma_k^2 + n^2\kappa_H^2$, and it is negative when $\sigma_k^2 < -n^2\kappa_H^2$. The static
negative modes ($n=0$), together with the variation of the horizon radius, are counted by $\Ncan$. The horizon radius adds
nothing for $n\ge1$ in the reduced spherical ansatz, because the momentum constraint in \eqref{eq:td_einstein} gives $\mu_\tau = 0$ at linear order. The
complete negative index of the Euclidean action in the spherical hedgehog sector is then
\begin{equation}
  \NE = \Ncan + 2\sum_{n\ge1}\#\{k:\ \sigma_k^2 < -n^2\kappa_H^2\},
  \label{eq:NE}
\end{equation}
where $\#$ denotes the number of elements of a set, and the factor 2 counts the cosine and sine partners. For Schwarzschild in infinite volume only a static mode is
negative \cite{GPY1982}, which is York's ground for considering static perturbations alone \cite{York1986}. Here non-static
modes also contribute. For the benchmark $\kappa_H^2 = 0.236$, so the $n=\pm1$ partners of the
fundamental mode are negative ($\sigma_0^2 + \kappa_H^2 = -0.302$), while $n=\pm2$ and all $k\ge1$ are positive, giving two
non-static negative modes in addition to the static ones. Since $\sigma_k^2 + n^2\kappa_H^2 < 0$ requires $\sigma_k^2 < 0$, the sum in \eqref{eq:NE}
vanishes whenever $\Ndyn = 0$, and $\NE = 0$ if and only if $\Ncan = 0$. Matsubara modes change the number of negative
modes but are not additional instabilities, either thermodynamic or dynamical.

The eigenvalues $\sigma_k^2+n^2\kappa_H^2$ above refer to the pulsation norm, as opposed to the covariant norm analogous to that used for metric perturbations in Ref.~\cite{GPY1982},
\begin{equation*}
  \|\xi\|^2 = \int d\tau_E\,d\rho\,\xi^2, \qquad
  \|\delta F\|_{\rm cov}^2 = \int d^4x\,\sqrt{g_E}\,\delta F^2.
\end{equation*}
Switching to the covariant norm changes the eigenvalues but not the number of negative ones. That number is the largest
dimension of a space of fluctuations, vanishing near the horizon and on the wall, on which \eqref{eq:Imatsubara} is
negative, and this makes no reference to a norm. Requiring the fluctuations to vanish near the horizon loses nothing,
because the Euclidean horizon is a single point of the $(\tau_E,r)$ plane and a fluctuation can be cut off there at
arbitrarily small cost in action.

\subsection{Reduced versus full action and microcanonical count}
Since $\delta T_{\mu\nu} = 0$ at linear order on Canfora--Maeda, the pion--metric cross
terms in the full Euclidean Hessian vanish, and its pion block is exactly \eqref{eq:Imatsubara}. The full static negative
index is therefore at least $\Ndyn$, and a positive heat capacity does not imply canonical stability when $\Ndyn\ge1$. The
remaining input is that the metric block contributes $\Theta(-C_R)$ and, for Bizo\'n--Chmaj, where $\delta T_{\mu\nu}\neq0$
couples the pion to the metric, that the full static count equals the reduced one. For
Schwarzschild in a cavity with fixed wall geometry the first statement is known numerically, given a contour prescription
for the conformal modes \cite{GregoryRoss2001,MarolfSantos2022}.

We verified both statements numerically for static, spherically symmetric perturbations. We diagonalized the second
variation of the full action without imposing the Hamiltonian constraint, with the induced metric and $F$ fixed on the
wall, a smooth horizon, and perturbations orthogonal to the gauge directions. The eigenvalues $\eta$ are defined with
the DeWitt inner product of Ref.~\cite{MarolfSantos2022}, and, following that reference, a mode is negative if
$\mathrm{Re}\,\eta<0$. For Schwarzschild this reproduces $\eta\,r_h^2=-0.768$ in a large cavity
\cite{GPY1982} and the change of sign at $R=\tfrac32 r_h$. For Canfora--Maeda the metric block has
$\Theta(-C_R)$ negative modes in each of the 480 cavities examined ($0.001\le\alpha\le0.4$, $1.02\le x_h/\xmin\le30$,
$1.05\le X/x_h\le100$), and its zero mode lies at the radius $X_c$ of Sec.~\ref{sec:hessian}. For the three
Bizo\'n--Chmaj black holes of Sec.~\ref{sec:BC}, with $X=3$ and $X=10$, the full count is 1, 1 and 2, equal to the reduced one. Metric perturbations with $\ell\ge1$ were not examined.

The agreement has a simple origin. For static fields the action is linear in the lapse $A\sqrt{N}$, which is the Lagrange
multiplier of the Hamiltonian constraint (Appendix~\ref{app:reduced}). Keep the lapse fixed on the wall (fixing the proper inverse temperature $\beta_R = \beta A(R)\sqrt{N(R)}$) and integrate its bulk fluctuations along the real
Lorentzian contour, that is, along imaginary values of the Euclidean lapse \cite{Banihashemi:2024weu}. This imposes the
constraint and leaves the reduced action of Sec.~\ref{sec:hessian}, a function of $x_h$ and $F$ only. The horizon radius
remains free because the lapse $A\sqrt{N}$ vanishes at the horizon (and the first-order constraint determines $m(r)$ only up to its horizon value $m(r_h)=r_h/(2G)$). The reduced count is therefore the full static count on this
contour, and the calculation above shows that the rule $\mathrm{Re}\,\eta<0$ gives the same number.

In the microcanonical ensemble, $\Nmic$ counts entropy-increasing directions on the constraint surface. For Schwarzschild it vanishes, whereas the
full fluctuation operator with the energy fixed only at the wall has a negative mode in a cavity of any size
\cite{Allen1984}. Marolf and Santos \cite{MarolfSantos2022b} resolved this tension by fixing an off-shell energy that
includes the constraint terms. A saddle is then microcanonically stable if and only if the energy is a local minimum at
fixed horizon area, which is the criterion of Sec.~\ref{sec:energy}, and for static, spherically symmetric perturbations of Schwarzschild they
find numerically no negative mode, with the contour prescription of Ref.~\cite{MarolfSantos2022}. They also expect
microcanonical negative modes whenever the background is classically unstable; in the hedgehog sector
$\Nmic = \Ndyn$ makes this quantitative for the reduced action.

\subsection{Non-spherical modes, tangent polarizations and conical asymptotics}
On the Canfora--Maeda background, the map $U \mapsto -U^\dagger$ is an exact $\mathbb Z_2$ symmetry of the $SU(2)$
Einstein--Skyrme action \eqref{eq:action}: it sends $L_\mu \mapsto -U L_\mu U^\dagger$, leaving both traces and $T_{\mu\nu}$
invariant, and acts on \eqref{eq:hedgehog} as $(F,\hat{\bm n},g_{\mu\nu}) \mapsto (\pi-F,\hat{\bm n},g_{\mu\nu})$. It fixes
the equatorial background ($F_0=\pi/2$), while $\delta F$ is odd under it and both $\delta\hat{\bm n}$ and the metric
perturbation $\delta g_{\mu\nu}$ are even. At linear order $\delta F$ therefore decouples from both $\delta\hat{\bm n}$ and
$\delta g_{\mu\nu}$ for every multipole $\ell$ (and for time-dependent or Matsubara perturbations). Expanding
$\delta F = \varphi(\tau,x)\,Y_{\ell m}(\theta,\phi)$ leaves the kinetic weight $\int_{x_h}^X dx\,(u/N)\,\varphi_\tau^2$
unchanged and generalizes \eqref{eq:E2} to
\begin{equation*}
  E_2^{(\ell)}[\varphi] = \int_{x_h}^{X} dx\,\left[N u\,\varphi_x^2
  + \big(\ell(\ell+1)-2\big)\left(1 + \frac{1}{x^2}\right)\varphi^2\right].
\end{equation*}
For $\ell=1$ the potential term vanishes, so $E_2^{(1)}[\varphi] = \int_{x_h}^X dx\,N u\,\varphi_x^2 \ge 0$; the marginal
constant mode $\delta F = \bm c\cdot\hat{\bm n}$ is an infinitesimal global axial chiral rotation $U \mapsto V U V$
(which is lifted to $E_2^{(1)}>0$ by the wall condition $\delta F(X)=0$). For $\ell\ge2$ one has $\ell(\ell+1)-2 \ge 4 > 0$,
so $E_2^{(\ell)}$ is strictly positive. All growing modes and all Euclidean negative modes of the $\delta F$ polarization are
therefore spherical ($\ell=0$).

The two pion polarizations $\delta\hat{\bm n}$ tangent to the equatorial $S^2$ cannot lower
the energy on their own. At $F=\pi/2$ and fixed metric they only change how each sphere is wrapped around the equator, and
the uniform wrapping of the hedgehog already has the lowest gradient and Skyrme energy of all single wrappings, as for the
global monopole \cite{BCL1986}. At linear order they decouple from $\delta F$ and couple only to the $\ell\ge1$ modes
of the metric, which lie outside the spherical sector.

Finally, for every finite cavity radius $X$ all quantities are finite and \eqref{eq:counts} holds with finite
integers, whatever the asymptotics. The limit $X\to\infty$ is taken with finite-energy perturbations that
keep the deficit $8\pi\alpha$ fixed, so that the linearly divergent pieces of $\mu(X)$ and $I$ cancel and the boundary term
$j\,\varphi^2$ in \eqref{eq:EPidentity} vanishes. The conical asymptotics then enter the count only through the tail \eqref{eq:tail}.

\section{Non-Abelian Proca black holes}\label{app:proca}
Here we count the growing modes of the asymptotically flat one-node non-Abelian Proca black holes of
Ref.~\cite{GMO1993}, quoted in Sec.~\ref{sec:BC}. These black holes are stated to be unstable in
Ref.~\cite{PonglertsakulWinstanley2016}, which cites earlier work. Reference~\cite{GMO1993} announces the instability of
the lowest-node regular solutions from a linear analysis, without giving the modes, and leaves the black holes for later
study. As far as we know, there is no published count for these black holes, and we briefly give one here. In units
$4\pi G = g = 1$ with the metric \eqref{eq:metric}, the matter Lagrangian and spherically symmetric Witten ansatz
\cite{PhysRevLett.38.121,GMO1993,PonglertsakulWinstanley2016} are
\begin{align*}
  \mathcal L_{\rm P} &{} = -\frac{1}{4} F^a_{\mu\nu}F^{a\mu\nu} - \frac{1}{2} m_V^2 A^a_\mu A^{a\mu},\qquad F^a_{\mu\nu} = \partial_\mu A^a_\nu - \partial_\nu A^a_\mu + \epsilon^{abc}A^b_\mu A^c_\nu, \\
  A_\mu^a dx^\mu &{} = (a\,dt + b\,dr)\,\hat n^a + \big[(w - 1)\,\hat{\bm n}\times d\hat{\bm n} + \tilde{w}\,d\hat{\bm n}\big]^a.
\end{align*}
The static magnetic background has $a = b = \tilde{w} = 0$, with $w = 1$ the Proca
vacuum (here $w(r)$ is the magnetic gauge function, distinct from $X/\xmin$ in Sec.~\ref{sec:hessian}). In the
spherically symmetric sphaleronic sector (the parity-odd perturbations $\delta a$, $\delta b$, $\delta \tilde{w}$ of the Witten
ansatz, which decouple from the metric) the time component $\delta a$ is auxiliary and enters the kinetic energy as a sum
of squares, so after it is eliminated the kinetic form is positive definite for $m_V>0$; $\delta b$ enters the potential
energy algebraically. Growing modes are then counted by the zeros of the zero-energy solution, regular at the
horizon, of a single Sturm--Liouville problem in $\delta \tilde{w}$.

We consider vector (Proca) masses $m_V = 0.03$, $0.05$, $0.1$ and $0.15$, from $r_h = 0.05$ up to the fold; we find
no one-node solutions at $m_V = 0.2$. Every solution has at least one growing mode, and those on the high-entropy branch
at least two. Both branches have two growing modes at the fold. Towards small $r_h$ the number on the high-entropy branch
increases, reaching four at $r_h=0.05$ for $m_V=0.03$ and $0.05$, and three for $m_V=0.1$ and $0.15$. On the other branch
it drops to one beyond the fold for $m_V=0.03$ and $0.05$, stays at two for the larger masses, and reaches three at
$r_h=0.05$ in all cases. At $m_V = 0.1$, $r_h = 0.5$ the high-entropy black hole has $\sigma^2 = -0.301$ and $-0.039$
(growing modes $e^{|\sigma|t}$, with $A\to1$ at infinity). A finite-difference treatment that keeps $\delta a$,
$\delta b$ and $\delta\tilde{w}$ gives the same counts.

The mechanism is the longitudinal mode. Along the would-be gauge directions $\delta \tilde{w} = \chi w$, $\delta b = \chi'$ the second variation of
the energy (per $4\pi$) is exactly
\begin{equation*}
  m_V^2\int dr\,A\left(w\chi^2 + \frac{1}{2} r^2 N\chi'^2\right),
\end{equation*}
whose first term is negative where $w<0$. There a phase
rotation of the Yang--Mills field lowers its Proca energy. On the high-entropy branch with $m_Vr_h\ll1$, $w<-0.96$
out to $r \simeq 0.1/m_V$. For $r_h\ll r\lesssim0.1/m_V$ one has $N\simeq1$ and $A$ nearly constant, and up to this
constant the form reduces to
\begin{equation*}
  m_V^2\int dr\left(\frac{1}{2} r^2\chi'^2 - \chi^2\right).
\end{equation*}
This is once more $-2/r^2$ against the Hardy constant
$1/4$, with oscillatory solutions $r^{(-1\pm i\sqrt7)/2}$, so the number of growing modes grows without bound as
$m_V r_h \to 0$. The same sphaleronic instability on that branch, even where the gravitational sector has none, was found for
Higgs-doublet black holes in asymptotically flat space \cite{WinstanleyMavromatos1995,MavromatosWinstanley1996} and for
Proca black holes in anti-de Sitter space \cite{PonglertsakulWinstanley2016}. On such a branch the entropy at fixed mass along the family misses a
growing mode outside the family exactly as the heat capacity misses the pion mode of Canfora--Maeda. The sphaleronic equations are not in
self-adjoint form in the gauge-invariant variables of Ref.~\cite{PonglertsakulWinstanley2016}; in the Lagrangian variables used
here they are, and the kinetic form is positive, so $\Nmic = \Ndyn$ applies. Where
either property fails, as in theories with ghosts, the two counts need not agree.

\setcounter{equation}{0}
\section{Numerical methods}\label{app:numerics}
We used two kinds of time slices for the radial modes. The first are the slices of constant static time $\tau$, with the tortoise coordinate $\rho$ as radial variable. They do not cross the future horizon, which lies at $\rho\to-\infty$. The second are the hyperboloidal slices of Sec.~\ref{sec:local}, which run from the future horizon to future null infinity. For the onset of the instability in a cavity (Sec.~\ref{sec:local}), where the wall replaces null infinity, we also used the ingoing time $\tau_+=\tau+\rho$, whose slices run from the future horizon to the wall. These times differ from each other only by functions of radius, so a mode has the same growth rate or complex frequency in all of them. Results that involve only static fields do not depend on the choice of time.

For Canfora--Maeda, the tortoise coordinate integrates in closed form to
\begin{equation}
  \rho(x) = \frac{1}{1-2\alpha}\left[x + \frac{x_+^2}{x_+ - x_-}\ln(x - x_+) - \frac{x_-^2}{x_+ - x_-}\ln(x - x_-)\right].
\end{equation}
On slices of constant $\tau$ we computed the eigenvalues of \eqref{eq:schrod} by two independent methods, (i) Pr\"ufer shooting, writing
$\xi = \varrho\sin\vartheta$, $\xi_\rho = \varrho\cos\vartheta$, and integrating
$\vartheta_\rho = \cos^2\vartheta - (\veff + |\sigma|^2)\sin^2\vartheta$ in $\eta = \ln(x-x_h)$ with an eighth-order
Runge--Kutta solver (DOP853, relative tolerance $10^{-13}$; $\veff=\vCM$ for Canfora--Maeda) from $\vartheta = \arctan(1/|\sigma|)$ at the horizon to
$\vartheta(X) = (n+1)\pi$; and (ii) second-order finite differences on a uniform $\rho$ grid with $\xi=0$ at both ends,
Richardson-extrapolated over four grids with a wall and over two without. The variable $\eta$ only stretches the region near the horizon and does not change the slices. With a wall, the two methods agree to $10^{-10}$ for $\sigma_0^2$. For Table~\ref{tab:CM} the grid covers $-400\le\rho\le2500$ and the two methods agree in every printed digit. The slow mode $\sigma_2^2$ needs this long interval on the horizon side.
Also on slices of constant $\tau$, with $\xi=0$ at both ends of the grid, a direct $1+1$D time
evolution of a Gaussian pulse reproduces $|\sigma_0| = 0.73356$ for the benchmark black hole. The constraint
\eqref{eq:constraint} was integrated with DOP853 at relative tolerance $10^{-12}$. For Bizo\'n--Chmaj backgrounds,
Eqs.~\eqref{eq:bg} were shot from the regular horizon series to $F \simeq a/x^2$, the tortoise coordinate was integrated
in $\ln(x-x_h)$, and the cavity Hessian of \eqref{eq:Ired} was evaluated in the basis
\begin{equation}
  F = F_0 + \sum_{k=1}^{N_B} c_k\left[T_k(2\tilde s-1) - 1\right],\qquad \tilde s = \frac{\ln(x/x_h)}{\ln(X/x_h)},
  \label{eq:BCbasis}
\end{equation}
with $T_k$ the Chebyshev polynomials, which fixes $F(X)$ while leaving both $F(x_h)$ and $F_x(x_h)$ free.

On the hyperboloidal slices the time is $\tau-h(\rho)$ with $h_\rho=1-2s^2$, and the radial coordinate $s\in[0,1]$ is defined by $x=x_h+L(1-s)/s$, with $L=x_h$ for Canfora--Maeda and $L$ of order one for Bizo\'n--Chmaj. The horizon is at $s=1$ and null infinity at $s=0$. The radial equation \eqref{eq:schrod} becomes a quadratic eigenvalue problem for the growth rate without boundary conditions. We solved it by Chebyshev collocation, keeping only modes that do not change with the resolution. For growing modes we also solved it by shooting from the regular solutions at the two ends to $s=1/2$. For Table~\ref{tab:CM} the two methods agree with each other to $10^{-10}$ and reproduce every printed digit.

We also evolved a localized pulse on the hyperboloidal slices, with fourth-order finite differences in $s$ and a fourth-order Runge--Kutta method in time. Signals only leave through the two ends, so no boundary condition is imposed there. For each Canfora--Maeda black hole of Table~\ref{tab:CM} the pulse grows at the rate $|\sigma_0|$ both at the horizon and at null infinity. For the Bizo\'n--Chmaj black hole with $x_h=0.1$ on the lower branch, the signal at both ends rings with the damped mode of Sec.~\ref{sec:BC}, and a separate evolution on slices of constant $\tau$ gives the same ringdown. Shooting is unstable for damped modes. The modes closer to the fold therefore rest on collocation alone.

The static Bizo\'n--Chmaj equations \eqref{eq:bg} were also solved by collocation in $s$, which gives the fold and the temperature minimum of Sec.~\ref{sec:BC}, and shooting in $x$ gives the same values.

To test the convergence of the cavity Hessian, we evaluated it at $x_h=0.1$ on the upper branch, where the Schur complement $a - \langle b, \mathcal M^{-1} b\rangle$ in \eqref{eq:schur} approaches the exact cavity-family value
$\frac{G}{\pi\lambda}(dS/dx_h)^2/C_R$ ($0.416940$ at $X=10$, $0.461674$ at $X=3$). With the finite-difference step extrapolated to zero, the
difference falls from $1.9\times10^{-3}$ at $N_B=8$ to $2.6\times10^{-4}$ at $N_B=12$ and $-5\times10^{-6}$ at $N_B=16$
for $X=10$, and from $1.9\times10^{-3}$ to $1.8\times10^{-5}$ between $N_B=8$ and $12$ for $X=3$; beyond that the
finite-difference Hessian, whose conditioning worsens with $N_B$, limits the agreement to $\sim10^{-4}$. The choice of basis
matters. Every function of a cosine basis $\cos[(k-\tfrac12)\pi \tilde s]$ has $\partial_{\tilde s} F = 0$ at the horizon, whereas the
equilibrium response $\delta F_*(\delta x)$ has nonzero slope there, so that basis imposes a spurious Neumann condition and
converges only algebraically (difference $2.8\times10^{-4}$ at $N_B=20$ for $X=10$). The asymptotically flat family, where $F(X)$ varies with $x_h$, gives the slightly
different value $0.41623$ at $X=10$.

The algebraic identities \eqref{eq:U0}--\eqref{eq:U12}, \eqref{eq:VCM},
\eqref{eq:Q2}--\eqref{eq:EPidentity}, the Euclidean bulk, wall and horizon reductions, and \eqref{eq:CR}--\eqref{eq:Rc} were
also checked symbolically.

\end{appendices}

\bibliography{sn-bibliography}

\end{document}